\documentclass[letterpaper, 11pt]{article}

\usepackage{amsmath, amssymb, amsfonts, amsthm}
\usepackage{bm}
\usepackage{mathtools}
\usepackage{mathrsfs}
\usepackage{geometry}
\usepackage{setspace}
\usepackage[utf8x]{inputenc}
\usepackage[T1]{fontenc}
\usepackage{lmodern}
\usepackage{graphicx}
\usepackage{enumerate}
\usepackage[natural, dvipsnames, pdftex]{xcolor}
\usepackage{tikz}
\usepackage{verbatim}
\usepackage{hyperref}
\usepackage{cancel}
\usepackage[all]{xy}
\usepackage{mdframed}
\usepackage[capitalize]{cleveref}
\usepackage{todonotes}
\usepackage{comment}
\usepackage{booktabs}
\usepackage{tabularx}
\usepackage{array}
\usepackage{float}

\usepackage{float}
\usepackage{xcolor}
\usepackage{colortbl}

\definecolor{pqhead}{RGB}{232,239,246}
\definecolor{pqrule}{RGB}{157,174,190}

\usepackage[numbers]{natbib}

\usepackage{enumitem}

\usepackage{indentfirst}
\theoremstyle{plain}
\newtheorem{thm}{Theorem}[section]
\newtheorem{lemma}[thm]{Lemma}

\theoremstyle{definition}
\newtheorem{defn}[thm]{Definition}

\theoremstyle{remark}
\newtheorem{rmk}[thm]{Remark}

\newcommand{\bb}{\mathbf{b}}

\newcommand{\F}{\mathbb{F}}

\newcommand{\bY}{\mathbf{Y}}

\newcommand{\bv}{\mathbf{v}}

\newcommand{\by}{\mathbf{y}}

\newcommand{\bc}{\mathbf{c}}

\newcommand{\be}{\mathbf{e}}

\newcommand{\bh}{\mathbf{h}}

\newcommand{\cC}{\mathcal{C}}

\newcommand{\cL}{\mathcal{L}}

\newcommand{\eps}{\varepsilon}

\newcommand{\spa}{\mathrm{span}}
\newcommand{\ord}{\mathrm{ord}}

\newcommand{\abs}[1]{\left| #1 \right|}
\newcommand{\floor}[1]{\left\lfloor #1 \right\rfloor}
\newcommand{\ceil}[1]{\left\lceil #1 \right\rceil}

\newcommand{\rank}{\mathrm{rank}}

\begin{document}

\title{Explicit Reed-Solomon Codes over Prime Fields of Linear Size for List Decoding up to Capacity}

\author{
Chen Yuan$^{*}$ \qquad Ruiqi Zhu$^{*}$\\[0.8em]
\normalsize $^{*}$Shanghai Jiao Tong University, Shanghai, China\\[0.3em]
\normalsize \texttt{\{chen\_yuan,sjtuzrq7777\}@sjtu.edu.cn}
}
\date{}
\maketitle

\begin{abstract}
We construct explicit Reed-Solomon (RS) codes over prime fields of size linear in the code length that admit efficient list decoding up to capacity. Fix any $0<R<1$ and $0<\varepsilon<1-R$, and set $L=\lfloor{(1-R)/\varepsilon\rfloor}$. For all sufficiently large $n$ and every prime $p$ satisfying $p-1>(L+1)n$, our construction gives RS codes of length $n$ and rate $R$ over $\mathbb{F}_p$ that are $(1-R-\varepsilon,L)$ average-radius list-decodable. Our result applies to a large class of simple evaluation sets that can be efficiently constructed. Moreover, the resulting codes admit deterministic list decoding up to the same radius using $p^{O_\varepsilon(1)}$ field operations.
\end{abstract}

\section{Introduction}
Reed-Solomon (RS) codes~\cite{RS60} are among the most fundamental error-correcting codes, with applications in communication, data storage, and cryptography. Given $n$ distinct evaluation points $x_1,\ldots,x_n$ in a finite field $\F_q$, the RS code of dimension $k$ is
\[
    \cC=\{(f(x_1),\ldots,f(x_n)):f\in\F_q[t],\ \deg f<k\}.
\]
The code has rate $R=k/n$ and minimum distance $n-k+1$, attaining the Singleton bound~\cite{Singleton64}. It also admits efficient unique decoding~\cite{Massey69,WB86} up to a relative radius approaching $(1-R)/2$, the asymptotically optimal radius for unique decoding at rate $R$.

List decoding, introduced independently by Elias~\cite{Elias57} and Wozencraft~\cite{Wozencraft58}, allows us to go beyond this limit by outputting all codewords within a prescribed distance of the received word. A code is $(\rho,L)$ list-decodable if every Hamming ball of relative radius $\rho$ contains at most $L$ codewords. For any fixed $0<\eps<1-R$, over sufficiently large alphabets, there exist codes of rate $R$ that are list-decodable up to radius $1-R-\eps$ with a list size independent of the code length, whereas list decoding at any fixed radius greater than $1-R$ requires exponentially large lists. The limiting radius $1-R$ is known as the list decoding capacity.

The generalized Singleton bound of Shangguan and Tamo~\cite{ST20} states that a $(\rho,L)$ list-decodable linear code of rate $R$ must satisfy $\rho\leq\frac{L}{L+1}(1-R)+O(1/n)$. This bound interpolates between the unique decoding radius and the list decoding capacity. In particular, for any fixed rate $R\in(0,1)$, a list size of $\Omega(1/\eps)$ is necessary at radius $1-R-\eps$ as $\eps$ tends to zero. Constructing explicit RS codes that admit efficient list decoding up to capacity with a list size of $O(1/\eps)$ has long been a central goal in algebraic coding theory~\cite{FKS22,BGM23,KRZ26,ABF26}.

\paragraph{Random Reed-Solomon codes.}
Building on the pioneering work of Sudan~\cite{Sudan97}, Guruswami and Sudan~\cite{GS99} gave a polynomial time list decoding algorithm for RS codes up to the Johnson radius $1-\sqrt{R}$~\cite{Johnson62} (asymptotically). Chatterjee et al.~\cite{CKH26} later obtained a deterministic algorithm running in time polynomial in $n$ and $\log q$, while Tamo~\cite{Tamo25} established an average-radius list size bound of $\ceil{q/(2\eps n\sqrt{R})}$ at radius $1-\sqrt{R}-\eps$. Going beyond the Johnson radius is also a combinatorial challenge, as certain RS codes over fields of small characteristic have superpolynomial list sizes~\cite{BSKR10}.

Rudra and Wootters~\cite{RW14} showed that randomly punctured RS codes beat the Johnson radius at low rates. Shangguan and Tamo~\cite{ST20} conjectured that random RS codes over sufficiently large fields attain the generalized Singleton bound with high probability for every fixed list size. They proved it for $L=2,3$ and gave explicit constructions beyond the Johnson radius over doubly exponential fields. Following further progress~\cite{GLSTW21,FKS22,GST23}, Brakensiek, Gopi, and Makam~\cite{BGM23} resolved the conjecture via higher order MDS codes~\cite{BGM22,Roth22}, showing that fields of size exponential in $n$ suffice even for average-radius list decoding.

For fixed rate $R\in(0,1)$ and list size $L>1$, attaining the generalized Singleton bound exactly requires fields of size exponential in $n$~\cite{AGL24bound,BDG24}. To approach this bound, however, Guo and Zhang~\cite{GZ23} showed that fields of quadratic size suffice, and Alrabiah, Guruswami, and Li~\cite{AGL24} reduced the field size to linear in $n$. In particular, fields of size $O_{R,\eps}(n)$ suffice for random RS codes to be $(1-R-\eps,O(1/\eps))$ list-decodable with high probability (see also~\cite{AGGLZ25}). More generally, Levi, Mosheiff, and Shagrithaya~\cite{LMS25} showed that over sufficiently large fields, random RS codes and random linear codes share the same thresholds for a broad class of local properties, including list decodability.

These probabilistic results establish the existence of RS codes with the desired parameters, but do not provide explicit evaluation sets or efficient list decoding algorithms up to capacity.

\paragraph{Explicit construction and efficient list decoding.}
A recent breakthrough by Brakensiek et al.~\cite{BCP26} established deterministic list decoding of RS codes up to capacity for arbitrary evaluation sets over prime fields of size $q\geq C_{R,\eps}n$. Jeronimo~\cite{Jeronimo26} extended this result to all prime fields of size $q\geq n$ (see also~\cite{HKS26}). However, their list size bounds are of the form $q^{(1/\eps)^{O_R(1/\eps)}}$ and $n^{(1/\eps)^{O(1/\eps)}}$, respectively, with very large exponents as $\eps$ approaches zero. Gabizon~\cite{Gabizon26} obtained linear list size bounds at certain radii beyond the Johnson radius over fields of sufficiently large characteristic. Dao et al.~\cite{DKT26} obtained deterministic list decoding up to capacity in time polynomial in $n$ and $\log q$ over fields of characteristic $p\geq k$, and Lei et al.~\cite{LGZ26} extended this guarantee to $k\leq c p$ for any fixed positive integer $c$.

Despite these algorithmic advances, constant list sizes near capacity cannot be guaranteed for arbitrary evaluation sets. Alrabiah, Goyal, and Guruswami~\cite{AGG26limits} showed that certain RS codes over prime fields have polynomially large lists at radii strictly below capacity. Over binary extension fields, Zhu~\cite{Zhu26} further established the existence of superpolynomial lists below capacity at every fixed positive rate. Thus, the choice of evaluation points is essential for achieving near optimal list sizes.

On the constructive side, Chatterjee et al.~\cite{CGGGRZ26} gave a deterministic quasipolynomial time construction of RS codes with list size $O(1/\eps)$ at radius $1-\eps$ and rate $\Omega(\eps/(1+\log(1/\eps)))$, with a field size bound of $n^{n^{O(\log n)}}$. More recently, Alrabiah, Goyal, and Guruswami~\cite{AGG26b} constructed explicit RS codes over extension fields of size $n^{O_\eps(1)}$ that approach the generalized Singleton bound and admit deterministic polynomial time list decoding. Their construction ensures the subspace design property~\cite{GX13,GK16} over a subfield, which, with suitable parameters, implies list decodability approaching the generalized Singleton bound~\cite{CZ25}. However, the extension degree used in their construction for list size $O(1/\eps)$ is at least doubly exponential in $1/\eps$, resulting in a field size of at least $n^{2^{2^{\Omega(1/\eps)}}}$ (see the proofs of Theorems~1.1 and~7.2 in~\cite{AGG26b}). Their construction also relies on exhaustive searches over large extension fields, with a large exponent in its $n^{O_\eps(1)}$ construction time bound. Moreover, their approach does not directly extend to prime fields.

It thus remained open whether one could explicitly construct RS codes over prime fields of linear size that simultaneously approach the generalized Singleton bound and admit deterministic polynomial time list decoding.

\paragraph{Motivation from cryptography.}
List decoding of RS codes near capacity is also of particular interest in succinct cryptographic proof systems. Interactive oracle proofs of proximity (IOPPs), such as FRI~\cite{FRI18} and WHIR~\cite{WHIR25}, test whether a given word is close to the evaluation of a polynomial of small degree. Increasing the proximity radius can reduce the number of verifier queries and hence the proof size~\cite{DKT26,JXYZ26}.

The soundness of these protocols often relies on proximity gaps and related correlated agreement properties, particularly mutual correlated agreement (MCA). Ben-Sasson et al.~\cite{BCIKS23} established proximity gaps for RS codes up to the Johnson radius and conjectured that they extend up to capacity. The bounds within the Johnson radius were later improved in~\cite{BCHKS26}. Goyal and Guruswami~\cite{GG26} recently established proximity gaps near capacity for several families of codes, including random RS codes and subspace design codes.

More recently, Bloemen and Garreta~\cite{BEEP26} introduced BEEP, which uses multiple DEEP samples~\cite{BGKS20} to establish the soundness of suitable proximity testing protocols based on list decodability rather than MCA (see also~\cite{FTYZ26}). This highlights the importance of explicit RS codes with small lists near capacity and easily constructed evaluation sets, as also reflected in the recent list decoding challenge for interleaved RS codes~\cite{ABF26}.

\begin{samepage}
Motivated by these developments, we ask the following question.
\begin{quote}
    \emph{Can we explicitly construct Reed-Solomon codes over prime fields of size linear in the code length that admit deterministic polynomial time list decoding up to radius $1-R-\eps$ with a list size of $O(1/\eps)$, thus simultaneously achieving asymptotically optimal field and list sizes?}
\end{quote}
\end{samepage}

We answer this question in the affirmative. Rather than focusing on a particular evaluation set, we establish a general sufficient condition in terms of the growth of the evaluation set under suitable additive or multiplicative shifts. Our condition covers a broad class of easily constructed evaluation sets, allowing considerable flexibility in the choice of evaluation points.

\subsection{Our Results}

Our main result gives a sufficient condition on the evaluation set for average-radius list decoding up to capacity. For sets $E,S\subseteq\F_p$, write $E+S=\{x+u:x\in E,\ u\in S\}$ and $ES=\{xu:x\in E,\ u\in S\}$.

\begin{thm}\label{thm:RS-list-decoding}
Fix $0<R<1$ and $0<\eps<1-R$, and set $k=\floor{Rn}$ and $L=\floor{(1-R)/\eps}$. Let $p$ be a prime and let $E\subseteq\F_p$ be a set of $n$ distinct elements. For sufficiently large $n$, suppose that one of the following conditions holds:
\begin{enumerate}[label=(\roman*)]
    \item There exists a set $S\subseteq\F_p$ with $\abs{S}\geq\ceil{\log_2 n}$ such that $\abs{E+S}\leq 2n$. Write $E'=E+S$.

    \item Let $\gamma$ be a primitive element of $\F_p$ and let $S=\{1,\gamma,\ldots,\gamma^{s-1}\}$, where $\ceil{\log_2 n}\leq s\leq p-1$. The set $E\subseteq\F_p^\times$ satisfies $\abs{ES}\leq 2n$. Write $E'=ES$.
\end{enumerate}
Suppose further that $p-1\geq \frac{(L+1)\abs{E'}}{2}-o(n)$. Then the Reed-Solomon code $\cC$ of dimension $k$ with evaluation set $E$ is $(1-k/n-\eps,L)$ average-radius list-decodable. Moreover, there is a deterministic algorithm that list decodes $\cC$ up to this radius using $p^{O_\eps(1)}$ field operations.
\end{thm}

Since $\abs{E'}\leq 2n$, the field size condition holds whenever $p-1>(L+1)n$. Thus we can construct RS codes over prime fields of size $O((1-R)n/\eps)$, which is optimal in its dependence on $n$ since an RS code of length $n$ requires at least $n$ field elements. The algorithmic guarantee follows from the deterministic list decoding algorithms for RS codes over prime fields~\cite{BCP26,Jeronimo26}. For fixed $R$ and $\eps$, the decoding time is polynomial in $n$ when $p=O(n)$.

\begin{rmk}[Choices of evaluation points]\label{rmk:evaluation-points}
If $\abs{E'}\leq n+O(\log_2 n)$, the field size condition in Theorem~\ref{thm:RS-list-decoding} holds whenever $p-1>(L+1)n/2$.

Two of the simplest choices with this property are $E=\{0,1,\ldots,n-1\}$ and $E=\{1,\gamma,\ldots,\gamma^{n-1}\}.$ Taking $s=\ceil{\log_2 n}$ and choosing $S=\{0,1,\ldots,s-1\}$ and $S=\{1,\gamma,\ldots,\gamma^{s-1}\}$, respectively, we have $\abs{E'}\leq n+s-1$ in both cases. More generally, the same bound holds for any arithmetic progression of length $n$ with nonzero common difference, or any geometric progression of length $n$ with nonzero initial element and common ratio $\gamma$. In the additive case, we choose $S$ to be an arithmetic progression of length $s$ starting at zero and with the same common difference.

The condition also allows $E$ to be a disjoint union of several such progressions with a common difference or ratio. If there are $d$ progressions, then $\abs{E'}\leq n+d(s-1)$. Thus Theorem~\ref{thm:RS-list-decoding} applies whenever $d(s-1)\leq n$ and $p-1>(L+1)(n+d(s-1))/2$.

Another useful choice is a union of multiplicative cosets: $E=\{\gamma^i\omega^j:0\leq i<n/m,\ 0\leq j<m\},$ where $m\mid n$, $m\mid(p-1)$, and $\omega\in\F_p$ has multiplicative order $m$. Taking $S=\{1,\gamma,\ldots,\gamma^{s-1}\}$ with $s=\ceil{\log_2 n}$ gives $\abs{ES}\leq n+m(s-1)$. Hence the theorem applies whenever $m(s-1)\leq n$ and $p-1>(L+1)(n+m(s-1))/2$. If $m$ is a power of two, this choice supports fast polynomial evaluation via FFTs on the cosets.
\end{rmk}

\paragraph{Comparison with~\cite{AGG26b}.}
Both results give explicit RS codes that approach the generalized Singleton bound and admit deterministic polynomial time list decoding. The construction in~\cite{AGG26b} works over fields of arbitrary characteristic, but uses an alphabet of size $n^{O_\eps(1)}$. In fact, the extension degree used in their construction with list size $O(1/\eps)$ grows at least doubly exponentially in $1/\eps$ (see the proofs of Theorems~1.1 and~7.2 therein). In contrast, our construction works directly over prime fields of size $O(n/\eps)$.

Our construction also offers greater flexibility in the choice of evaluation points and is simpler to implement. The construction in~\cite{AGG26b} requires carefully chosen evaluation points and uses exhaustive search for certain elements of an extension field, resulting in a construction time bound of $n^{O_\eps(1)}$. In contrast, Theorem~\ref{thm:RS-list-decoding} applies to any evaluation set satisfying its additive or multiplicative condition. As shown in Remark~\ref{rmk:evaluation-points}, these conditions cover a large class of simple evaluation sets, including those suited to fast polynomial evaluation. Once the defining parameters are chosen, each of these sets can be generated using $O(n)$ field operations.

\paragraph{Applications to proximity testing.}
In fact, our techniques may also be useful for establishing mutual correlated agreement guarantees up to capacity for the same RS codes. However, Bloemen and Garreta~\cite{BEEP26} recently showed that, by using multiple DEEP samples, proximity testing protocols such as modified versions of WHIR can rely on list decodability instead of MCA.

Our RS codes are $(1-k/n-\eps,L)$ list-decodable, and their $\ell$-fold interleavings have list size at most $L^\ell$ at the same radius under the distance that counts differing columns. Thus, for fixed $\ell$, the list size is independent of $n$. Our result directly provides the list decoding guarantees needed in the BEEP folding reductions~\cite[Theorems~3.4 and~4.7]{BEEP26}. This can reduce the number of verifier queries and the proof size compared with tests restricted to the Johnson radius, provided that the remaining soundness and evaluation domain requirements are satisfied.

\subsection{Technical Overview}

We give an overview of the proof of Theorem~\ref{thm:RS-list-decoding}, focusing on the combinatorial list decoding guarantee.

\paragraph{Bounding the number of extra agreements.}
Fix a received word $\by=(y_1,\ldots,y_n)\in\F_p^n$ and a set $\cL=\{f_0,\ldots,f_L\}$ of $L+1$ distinct polynomials in $\F_p[t]$ of degree less than $k$. For any $T\subseteq\cL$ and $i\in[n]$, let $T_i=\{f\in T:f(x_i)=y_i\}$. Our goal is to show that $\frac{1}{L+1}\sum_{i=1}^{n}\abs{\cL_i}<k+\eps n.$

Define the number of extra agreements of $T$ by $A(T):=\sum_{i=1}^{n}(\abs{T_i}-1)_+,$ where $(u)_+=\max\{u,0\}$. Since we count all agreements except the first one at each coordinate, we have $\sum_{i=1}^{n}\abs{T_i}\leq n+A(T)$. By Lemma~\ref{lem:extra-agreements}, it suffices to prove that $A(\cL)\leq L(k+\eta n),$ where $\eta=\frac{1}{4}\left(\eps-\frac{1-R}{L+1}\right)>0$.

\paragraph{Choosing a subset of maximum density.}
We choose a subset $\mathcal{F}=\{f_0,\ldots,f_a\}\subseteq\cL$, after relabeling, that maximizes the average number of extra agreements per additional polynomial, namely,
\[
    w:=\frac{A(\mathcal{F})}{a}
    =\max_{T\subseteq\cL,\ \abs{T}\geq2}
    \frac{A(T)}{\abs{T}-1}.
\]
By the choice of $\mathcal{F}$, we have $A(\mathcal{F})=aw$ and $A(\cL)\leq Lw$. More importantly, $ A(T)\leq(\abs{T}-1)w$ for every nonempty $T\subseteq\mathcal{F}.$ This property will allow us to bound the extra agreements within each group when we partition $\mathcal{F}$ later in the proof. It now suffices to show that $w\leq k+\eta n$.

\paragraph{From agreements to linear constraints.}
Alrabiah, Goyal, and Guruswami~\cite{AGG26b} construct RS codes over extension fields that satisfy the subspace design property over a subfield. To see the difficulty of applying this approach over prime fields, consider the space $W:=\spa_{\F_p}\{f_1-f_0,\ldots,f_a-f_0\}$ and, for each $i\in[n]$, its subspace $W_i:=\{f\in W:f(x_i)=0\}$. A subspace design with near optimal parameters would require a bound of the form $\sum_{i=1}^{n}\dim_{\F_p}W_i \leq(k+\eta n)\dim_{\F_p}W.$ However, evaluation at a single point over $\F_p$ reduces the dimension by at most one, so $\dim_{\F_p}W_i\geq\dim_{\F_p}W-1$. This makes the above bound impossible when $\dim_{\F_p}W$ is sufficiently large, regardless of the choice of evaluation points.

Our key observation is that we only need to consider differences between polynomials that agree with the received word at coordinate $i$, rather than all polynomials in $W_i$. For example, if $f_j(x_i)=f_\ell(x_i)\neq y_i$, then $f_j-f_\ell\in W_i$, but these two polynomials produce no extra agreement at coordinate $i$.

Let $\be_1,\ldots,\be_a$ be the standard unit row vectors in $\F_p^a$ and let $\be_0=\mathbf{0}$. For each $i\in[n]$, define $A_i:=\spa_{\F_p}\{\be_j-\be_\ell:f_j,f_\ell\in\mathcal{F}_i\}.$ We also use $A_i$ to denote a matrix whose rows form a basis of this space. By working with coefficient vectors rather than polynomial differences, we have $\rank(A_i)=(\abs{\mathcal{F}_i}-1)_+$, even when the polynomial differences are linearly dependent. Consequently, $\sum_{i=1}^{n}\rank(A_i)=A(\mathcal{F})=aw.$

\paragraph{A polynomial module and its reduced basis.}
Define the nonzero polynomial vector $\mathbf{g}(t):=(f_1(t)-f_0(t),\ldots,f_a(t)-f_0(t))^\top$. By the definition of $A_i$, we have $A_i\mathbf{g}(x_i)=\mathbf{0}$ for every $i\in[n]$. Suppose for contradiction that $w>k+\eta n$. Our problem is now to rule out the following conditions:
\[
    \deg\mathbf{g}<k,\qquad
    A_i\mathbf{g}(x_i)=\mathbf{0}\ \text{for all }i\in[n],
    \qquad
    \sum_{i=1}^{n}\rank(A_i)=aw>a(k+\eta n).
\]

Rather than studying $\mathbf{g}(t)$ directly, we consider all polynomial vectors satisfying the same linear constraints and define the $\F_p[t]$-module
\[
    M:=\{\bh(t)\in\F_p[t]^a:A_i\bh(x_i)=\mathbf{0}\text{ for all }i\in[n]\}.
\]
In particular, $\mathbf{g}(t)\in M$. This allows us to relate the number of linear constraints to the degrees of the basis vectors of $M$.

By Lemmas~\ref{lem:module-rank} and~\ref{lem:basis-of-M}, the module $M$ has a reduced basis $\bb_1(t),\ldots,\bb_a(t)$ over $\F_p[t]$. Write $B(t)=(\bb_1(t),\ldots,\bb_a(t))$ and $d_j=\deg\bb_j$, where $d_1\leq\cdots\leq d_a\leq n$. We have $\sum_{j=1}^{a}d_j=\sum_{i=1}^{n}\rank(A_i)=aw$. Since $\deg\mathbf{g}<k$ and $w>k+\eta n$, Lemma~\ref{lem:degree-gap} guarantees the existence of an integer $r\in[a-1]$ such that $d_r\leq k+\frac{\eta n}{2},\, d_{r+1}>k$ and $d_{r+1}-d_r>\frac{\eta n}{2a}.$ Define $V_0(t):=(\bb_1(t),\ldots,\bb_r(t))\in\F_p[t]^{a\times r}$. By the reduced basis property in Lemma~\ref{lem:basis-of-M}, since $d_{r+1}>k>\deg\mathbf{g}$, the vector $\mathbf{g}(t)$ belongs to the column span of $V_0(t)$ over $\F_p[t]$. We next study the minors of order $r$ of $V_0(t)$ and use their roots to bound the rank loss.

\paragraph{Removing common zeros of the minors.}
Although $V_0(t)$ has rank $r$ over $\F_p(t)$, its rank may drop at some point $z\in G$, where $G=\F_p$ in the additive case and $G=\F_p^\times$ in the multiplicative case. At such a point, all linear combinations of its minors of order $r$ vanish. To remove these common zeros, Lemma~\ref{lem:remove-common-zeros} gives a polynomial matrix $V(t)\in\F_p[t]^{a\times r}$ satisfying $\rank(V(z))=r$ for every $z\in G$ and $\mathrm{Col}_{\F_p(t)}(V(t)) =\mathrm{Col}_{\F_p(t)}(V_0(t)).$ In particular, $\mathbf{g}(t)$ still belongs to the column span of $V(t)$ over $\F_p(t)$.

Let $D$ be the maximum degree of the nonzero minors of order $r$ of $V(t)$. Initially, $A_iV_0(x_i)=\mathbf{0}$ for every $i\in[n]$. Each step in the construction of $V(t)$ decreases the degree of every nonzero minor of order $r$ by one, while increasing the sum of the ranks of $A_iV(x_i)$ by at most one. Therefore, by Lemma~\ref{lem:degree-rank-bound}, we obtain
\[
    D+\sum_{i=1}^{n}\rank(A_iV(x_i))
    \leq\sum_{j=1}^{r}d_j
    \leq r(k+\eta n/2).
\]
Our next goal is to prove that $D+\sum_{i=1}^{n}\rank(A_iV(x_i))\geq rw-o(n).$ Since $w>k+\eta n$, these two inequalities contradict each other for sufficiently large $n$.

\paragraph{From rank loss to root distribution.}
The rank may decrease when we multiply $A_i$ by $V(t)$ and again when we evaluate $A_iV(t)$ at $x_i$:
\[
    \sum_{i=1}^{n}\rank(A_i)
    \geq\sum_{i=1}^{n}\rank_{\F_p(t)}(A_iV(t))
    \geq\sum_{i=1}^{n}\rank(A_iV(x_i)).
\]
Since $\sum_{i=1}^{n}\rank(A_i)=aw$, it suffices to bound the total rank loss by $(a-r)w+D+o(n)$.

Let $\bv(t)\in\F_p[t]^{\binom{a}{r}}$ be the vector consisting of all minors of order $r$ of $V(t)$. The Rank Loss Lemma (Lemma~\ref{lem:rank-loss}) controls both sources of rank loss through the roots of linear combinations of these minors. More precisely, if every nonzero polynomial $\bc^\top\bv(t)$ with $\bc\in\F_p^{\binom{a}{r}}$ satisfies $\sum_{i=1}^{n}\min\{r,\ord_{x_i}(\bc^\top\bv(t))\}\leq D_*,$ then $\sum_{i=1}^{n}\rank(A_iV(x_i))\geq rw-\frac{a+1}{2}D_*.$

The degree bound on $\bc^\top\bv(t)$ allows us to take $D_*=D$, which is insufficient because of the factor $(a+1)/2$. Instead, we seek the stronger root distribution bound
\[
    \sum_{i=1}^{n}\min\{r,\ord_{x_i}(\bc^\top\bv(t))\}
    \leq\frac{\abs{E'}}{\abs{G}}D+o(n)
\]
for every nonzero polynomial $\bc^\top\bv(t)$. Since $a\leq L$ and $D=O(n)$, the field size condition in Theorem~\ref{thm:RS-list-decoding}, together with the Rank Loss Lemma, then gives
\[
    \sum_{i=1}^{n}\rank(A_iV(x_i))
    \geq rw-\frac{(a+1)\abs{E'}}{2\abs{G}}D-o(n)
    \geq rw-D-o(n),
\]
which is exactly the desired lower bound.

\paragraph{From minors to a rational function.}
Since $\bv(z)\neq\mathbf{0}$ for every $z\in G$, Lemma~\ref{lem:nonzero-denominator} guarantees the existence of a vector $\bc'\in\F_p^{\binom{a}{r}}$ such that $(\bc')^\top\bv(z)\neq0$ for every $z\in G$. For any $\bc\in\F_p^{\binom{a}{r}}$ with $\bc^\top\bv(t)\neq0$, define $f(t):=\frac{\bc^\top\bv(t)}{(\bc')^\top\bv(t)}.$ Both the numerator and denominator of $f(t)$ have degree at most $D$. Since $\ord_z f=\ord_z(\bc^\top\bv(t))$ for every $z\in G$, it suffices to establish the same root distribution bound for $f(t)$. The advantage of introducing $f(t)$ is that $\bv(t)^\top(\bc-\bc'f(t))=0,$ so that $\bc-\bc'f(t)\in\ker(\bv(t)^\top)$.

\paragraph{An algebraic differential equation for $f(t)$.}
Instead of constructing an algebraic differential equation directly for $f(t)$, for which the required vanishing conditions are not readily available, we exploit the structure of the entire kernel $\ker(\bv(t)^\top)$.

By Lemmas~\ref{lem:kernel-basis} and~\ref{lem:degree-margin}, we construct a polynomial basis of the kernel from the minors of $B(t)$. At each evaluation point, we take suitable linear combinations of the coordinates, using the same invertible transformation for all basis vectors. The sum of the resulting common root multiplicity bounds exceeds the sum of the coordinatewise degree bounds by at least $d_{r+1}-d_r>\eta n/(2a)$. Using this gap, we extend the interpolation method of Brakensiek et al.~\cite[Section~3]{BCP26} from scalar polynomials to polynomial vectors. The resulting relation initially holds for linear combinations of the basis vectors with polynomial coefficients of bounded degree. We then extend it to linear combinations with arbitrary rational function coefficients, so that it holds for every vector in the kernel. Finally, in both the additive and multiplicative cases, we use the shifts in $S$ to obtain a new relation involving $U(t)$ instead of $t$, with degree bounds independent of $n$.

By Theorem~\ref{thm:vector-interpolation}, there exists a nonzero polynomial $P_0(X,\bY_0,\ldots,\bY_b)$ such that $P_0(U(t),\mathbf{q}(t),\partial^1\mathbf{q}(t),\ldots,\partial^b\mathbf{q}(t))=0$ for every $\mathbf{q}(t)\in\ker(\bv(t)^\top)$.

Directly substituting $\bc-\bc'f(t)$ into this relation may yield an identically zero polynomial in the scalar variables. Since the relation holds for the entire kernel, Lemma~\ref{lem:ratio-equation} uses a suitable perturbation to obtain a nonzero polynomial $P(X,Y_0,\ldots,Y_b)$ satisfying
\[
    P(U(t),f(t),\partial^1 f(t),\ldots,\partial^b f(t))=0.
\]
Both $P_0$ and $P$ have degree at most $b^2$ in $X$ and total degree at most $b^2$ in the remaining variables, where $b$ depends only on $a$ and $\eta$. Thus, $f(t)$ satisfies a nonzero algebraic differential equation with order and degree bounds independent of $n$.

\paragraph{Controlling the root distribution.}
For each $j\in[r]$, let $Z_j=\{z\in G:\ord_z f\geq j\}$. Fix $j\in[r]$, write $Z=Z_j$, and define $\delta:=\frac{\abs{E\cap Z}}{\abs{E'}} -\frac{\abs{Z}}{\abs{G}}.$ It suffices to show that $\delta\leq o(1)$, so we may assume that $\delta>0$.

Let $\mathcal{D}=d/dt$ in the additive case and $\mathcal{D}=t\,d/dt$ in the multiplicative case. By the same hyperplane counting argument used earlier, we can choose an $\F_p$-linear combination $g(t)$ of $f,\mathcal{D}f,\ldots,\mathcal{D}^{j-1}f$ whose zero set in $G$ is exactly $Z$. Write $g(t)=g_1(t)/g_2(t)$ in lowest terms and let $d=\max\{\deg g_1,\deg g_2\}\leq jD\leq jrn$.

Fix an integer $v\geq2jr+1$ independent of $n$. For each $0\leq m\leq v$, define the $\F_p$-vector space
\[
\begin{aligned}
    H_m:=\;&  \left\{\frac{e(t)}{g_2(t)^m}:e\in\F_p[t],\ \deg e\leq md\right\}\\
    &\cap
    \left\{Q(U,f,\mathcal{D}f,\ldots,\mathcal{D}^{mv^2}f):
    Q\in\F_p[X,Y_0,\ldots,Y_{mv^2}],\
    \deg Q\leq mv^2\right\}.
\end{aligned}
\]
Let $h_m=\dim_{\F_p}H_m$. Our extension of the higher derivative bound in \cite[Lemma~6.6]{HKS26} to rational functions and to the multiplicative case (Lemma~\ref{lem:higher-derivatives}) expresses the higher derivatives of $f(t)$ as polynomials in a fixed number of functions, with degree bounds growing linearly in the derivative order. Counting monomials then gives $h_m\leq v^{O(b)}$ for every $0\leq m\leq v$.

On the other hand, Lemma~\ref{lem:space-inclusion} gives $H_m\subseteq H_{m+1}$ and $g(t)H_m\subseteq H_{m+1}.$ For each $q(t)\in H_m$, consider its truncated expansion $\sum_{\ell=0}^{v^2-1}(\partial^\ell q)(t)z^\ell$ and its multiple by $g(t)$. Since $g$ vanishes on $Z$ and is nonzero on $G\setminus Z$, we can combine independent evaluation vectors of the first family on $E\cap Z$ with those of the second family on $G\setminus Z$. Using the shifts in $S$, Lemma~\ref{lem:dimension-growth} gives $h_{m+1}\geq \left(1+\delta-\frac{2md}{v^2n}\right)h_m.$

Iterating this inequality and using $h_0=1$, we obtain $\left(1+\delta-\frac{2jr}{v}\right)^v \leq h_v\leq v^{O(b)}.$ Consequently, $\delta\leq O(\log v/v)$. Letting $n\to\infty$ with $v$ fixed and then letting $v\to\infty$, we obtain $\delta=o(1)$. Summing over all $j\in[r]$ gives the required root distribution bound and completes the proof.

\subsection{Organization}

The rest of the paper is organized as follows. Section~\ref{sec:prelims} introduces the notation and preliminary results. Section~\ref{sec:RS-list-decoding} presents the proof of our main theorem. Section~\ref{sec:rank-loss} proves the Rank Loss Lemma. Appendix~\ref{sec:vector-interpolation} develops the interpolation method for polynomial vectors and proves Theorem~\ref{thm:vector-interpolation}. Appendix~\ref{sec:root-distribution} proves the higher derivative bound and the dimension growth lemma used to establish the root distribution bound.

\paragraph{Acknowledgment of AI assistance.}
The authors initiated this work by proposing that list decoding could follow from a weaker requirement than a full subspace design, namely, by controlling only the linear constraints arising from agreements between candidate messages and the received word. The authors also proposed exploiting the structure of the evaluation points to control the distribution of roots of polynomials arising in the rank loss analysis, rather than bounding only their total number of roots. Building on these ideas, ChatGPT (GPT-6 Pro) assisted in developing and completing the proofs and in improving the presentation of the manuscript. The authors take full responsibility for the content and correctness of this paper.

\section{Preliminaries}\label{sec:prelims}
Throughout this paper, let $p$ be a prime and let $\F_p$ denote the finite field with $p$ elements. Write $\F_p^\times=\F_p\setminus\{0\}$. For any positive integer $m$, let $[m]=\{1,\ldots,m\}$, and set $[0]=\emptyset$. For any real number $u$, write $(u)_+=\max\{u,0\}$. For a matrix $A\in F^{m\times n}$ over a field $F$, let $\mathrm{Col}_F(A)$ denote the column space of $A$ over $F$, that is, $\mathrm{Col}_F(A):=\{A\mathbf{v}:\mathbf{v}\in F^n\}.$ All logarithms are to base two unless otherwise stated. 

For a polynomial vector $\mathbf{f}(t)=(f_1(t),\ldots,f_m(t))^\top$, define $\deg\mathbf{f}:=\max_{i\in[m]}\deg f_i.$ For a multivariate polynomial $P$ and a tuple of variables $\mathbf{Y}$, let $\deg_{\mathbf{Y}}P$ denote the maximum sum of the exponents of the variables in $\mathbf{Y}$ among all monomials of $P$ with nonzero coefficients. We write $\deg P$ for the total degree of $P$ in all its variables.

For a nonzero polynomial $f(t)$ and a field element $x$, let $\ord_x f$ denote the multiplicity of $x$ as a root of $f(t)$, that is, the largest nonnegative integer $j$ such that $(t-x)^j$ divides $f(t)$. For a nonzero rational function $f(t)=A(t)/B(t)$, define $\ord_x f:=\ord_x A-\ord_x B.$ This definition is independent of the choice of the numerator and denominator of $f(t)$. The function $f(t)$ has no pole at $x$ if and only if $\ord_x f\geq 0$, in which case $\ord_x f$ is the multiplicity of $x$ as a zero of $f(t)$. For the zero function, we set $\ord_x 0=+\infty$.

\subsection{Reed-Solomon codes}

For two vectors $\mathbf{x},\mathbf{y}\in\F_p^n$, their relative Hamming distance is defined as $d_H(\mathbf{x},\mathbf{y}):=\frac{1}{n}\abs{\{i\in[n]:x_i\neq y_i\}}.$

\begin{defn}[Reed-Solomon codes]
Let $E=\{x_1,\ldots,x_n\}\subseteq\F_p$ be a set of $n$ distinct elements. For an integer $1\leq k\leq n$, the Reed-Solomon code of dimension $k$ with evaluation set $E$ is defined as
\[
    \cC:=\left\{(f(x_1),\ldots,f(x_n)):
    f\in\F_p[t],\ \deg f<k\right\}.
\]
The code $\cC$ has length $n$, dimension $k$, rate $k/n$, and minimum relative Hamming distance $(n-k+1)/n$.
\end{defn}

\begin{defn}[List decoding]
Let $\cC\subseteq\F_p^n$ be a code, let $0\leq\rho\leq 1$, and let $L$ be a positive integer. We say that $\cC$ is $(\rho,L)$ list-decodable if for every $\mathbf{y}\in\F_p^n$, we have $\abs{\{\mathbf{c}\in\cC:d_H(\mathbf{c},\mathbf{y})\leq\rho\}} \leq L.$
\end{defn}

\begin{defn}[Average-radius list decoding]
Let $\cC\subseteq\F_p^n$ be a code, let $0\leq\rho\leq 1$, and let $L$ be a positive integer. We say that $\cC$ is $(\rho,L)$ average-radius list-decodable if for every $\mathbf{y}\in\F_p^n$ and every $L+1$ distinct codewords $\mathbf{c}_0,\ldots,\mathbf{c}_L\in\cC$, we have $\frac{1}{L+1}\sum_{j=0}^{L}d_H(\mathbf{c}_j,\mathbf{y})>\rho.$
\end{defn}

Clearly, every $(\rho,L)$ average-radius list-decodable code is also $(\rho,L)$ list-decodable.

\subsection{Polynomial matrices and modules}\label{subsec:polynomial-matrices}

For a matrix $A$ with $m$ rows and $n$ columns, and subsets $I\subseteq[m]$ and $J\subseteq[n]$, let $A_{I,J}$ denote the submatrix of $A$ obtained by selecting the rows indexed by $I$ and the columns indexed by $J$, both in increasing order. If $\abs{I}=\abs{J}=r$, then $\det A_{I,J}$ is called a minor of order $r$ of $A$.

We recall the following two determinant identities.

\begin{thm}[Laplace expansion]\label{thm:laplace-expansion}
Let $K$ be a field, let $A\in K^{m\times m}$, and fix a subset $J\subseteq[m]$ of size $r$. Then
\[
    \det A=
    \sum_{\substack{I\subseteq[m],\,\abs{I}=r}}
    (-1)^{\sum_{i\in I}i+\sum_{j\in J}j}
    \det A_{I,J}\det A_{[m]\setminus I,[m]\setminus J}.
\]
\end{thm}

\begin{thm}[Cauchy-Binet formula]\label{thm:cauchy-binet}
Let $K$ be a field, and let $A\in K^{m\times n}$ and $B\in K^{n\times q}$. For any subsets $I\subseteq[m]$ and $J\subseteq[q]$ with $\abs{I}=\abs{J}=r\leq n$, we have
\[
    \det((AB)_{I,J})
    =
    \sum_{\substack{H\subseteq[n],\,\abs{H}=r}}
    \det A_{I,H}\det B_{H,J}.
\]
\end{thm}

We will also use a determinant identity for matrices of binomial coefficients. For nonnegative integers $d_1,\ldots,d_m$ and $m\leq p$, we have over $\F_p$
\[
    \det\left(\binom{d_j}{i-1}\right)_{i,j\in[m]}
    =
    \frac{\prod_{1\leq i<j\leq m}(d_j-d_i)}
    {\prod_{i=0}^{m-1}i!}.
\]
This follows from the Vandermonde determinant formula, since $\binom{t}{i}=t(t-1)\cdots(t-i+1)/i!$ is a polynomial of degree $i$ with leading coefficient $1/i!$ for $0\leq i<p$. In particular, this determinant is nonzero if $d_1,\ldots,d_m$ are pairwise distinct modulo $p$.

A square polynomial matrix over $K[t]$ is invertible over $K[t]$ if and only if its determinant is a nonzero constant, whereas it is invertible over $K(t)$ if and only if its determinant is a nonzero polynomial. In particular, if a polynomial matrix $A(t)$ is invertible over $K[t]$, then $A(x)$ is invertible over $K$ for every $x\in K$.

By the Euclidean algorithm, any nonzero polynomial row vector $(f_1(t),\ldots,f_m(t))$ can be transformed into $(\gcd(f_1(t),\ldots,f_m(t)),0,\ldots,0)$ by invertible column operations over $K[t]$.

\begin{lemma}[Smith normal form, {\cite[Theorem~2.1(4)]{Stanley16}}]\label{lem:smith-normal-form}
Let $K$ be a field and let $M(t)\in K[t]^{m\times m}$ with $\det M(t)\neq 0$. Then there exist matrices $P(t),Q(t)$ that are invertible over $K[t]$ and nonzero monic polynomials $d_1(t),\ldots,d_m(t)\in K[t]$ such that
\[
    P(t)M(t)Q(t)=\mathrm{diag}(d_1(t),\ldots,d_m(t)),
    \qquad d_j(t)\mid d_{j+1}(t)\quad\text{for }1\leq j<m.
\]
\end{lemma}

Since $K[t]$ is a principal ideal domain, every submodule of $K[t]^m$ is free and has rank at most $m$. We recall two results on the degrees of basis vectors of such modules.

\begin{lemma}[Reduced basis, {\cite[Theorem~2.15]{AGG26b}}]\label{lem:reduced-basis}
Let $K$ be a field and let $N\subseteq K[t]^m$ be a $K[t]$-module of rank $r$. Then $N$ has a basis $\bb_1,\ldots,\bb_r$ over $K[t]$ such that for any $c_1,\ldots,c_r\in K[t]$ that are not all zero,
\[
    \deg\left(\sum_{j=1}^{r}c_j\bb_j\right)
    =\max_{j:c_j\neq 0}\{\deg c_j+\deg\bb_j\}.
\]
Such a basis is called a reduced basis.
\end{lemma}

\begin{lemma}[Degree sum, {\cite[Theorem~4.1]{VBB92}}]\label{lem:degree-sum}
Let $K$ be a field and let $N\subseteq K[t]^m$ be a submodule defined by a finite system of homogeneous linear interpolation equations over $K$. Let $d$ be the number of linearly independent equations in this system. If $\bb_1,\ldots,\bb_m$ is a reduced basis of $N$, then $\sum_{j=1}^{m}\deg\bb_j=d.$
\end{lemma}

\subsection{Shifts and derivatives}\label{subsec:shifts-derivatives}

For two sets $E,S\subseteq\F_p$, define
\[
    E+S:=\{x+u:x\in E,\ u\in S\},
    \qquad
    ES:=\{xu:x\in E,\ u\in S\}.
\]
In this paper, we study both the additive case, where $E,S\subseteq\F_p$, and the multiplicative case, where $E,S\subseteq\F_p^\times$. We use the following notation for the two cases:
\[
\begin{array}{c|cc}
    &\text{Additive case}&\text{Multiplicative case}\\ \hline
    G&\F_p&\F_p^\times\\
    \sigma_u(t)&t+u&ut\\
    \tau_z(t)&t+z&t(1+z)\\
    U(t)&t^p-t&t^{p-1}-1
\end{array}
\]
Here $u\in G$ and $z$ is an indeterminate. In both cases, $U(t)$ is a monic polynomial of degree $\abs{G}$ whose set of roots is exactly $G$. Moreover, for every $u\in G$, we have $U(\sigma_u(t))=U(t)$ and $\sigma_u(\tau_z(t))=\tau_z(\sigma_u(t)).$

For a formal power series $F(z)=\sum_{j\geq 0}a_jz^j$, let $[z^j]F(z)=a_j$ denote the coefficient of $z^j$. For a positive integer $s$, define $F(z)\bmod z^s:=\sum_{j=0}^{s-1}a_jz^j.$ Thus, reduction modulo $z^s$ means discarding all terms of degree at least $s$. In particular, let $\mathcal{P}_s:=\{a(z)\in\F_p[z]:\deg a<s\},$ which is an $s$-dimensional vector space over $\F_p$. For any formal power series $F(z)$ over $\F_p$ with nonzero constant term, the linear map on $\mathcal{P}_s$ given by
\[
    a(z)\longmapsto F(z)a(z)\bmod z^s
\]
is invertible, with inverse $a(z)\mapsto a(z)/F(z)\bmod z^s$.

For any rational function $f(t)\in\F_p(t)$ and any nonnegative integer $j$, define
\[
    \partial^j f(t):=[z^j]f(\tau_z(t))
    =
    \begin{cases}
        [z^j]f(t+z),&\text{in the additive case},\\
        [z^j]f(t(1+z)),&\text{in the multiplicative case}.
    \end{cases}
\]
Here $f(\tau_z(t))$ is expanded as a formal power series in $z$ with coefficients in $\F_p(t)$. In the additive case, $\partial^j f$ is the usual $j$-th Hasse derivative of $f$. In the multiplicative case, it is the usual $j$-th Hasse derivative multiplied by $t^j$. Note that $\partial^0f=f$. The same definition applies over any extension field of $\F_p$. For vectors or matrices of rational functions, we apply $\partial^j$ to each entry.

Comparing the coefficients of $z^j$ in $f(\tau_z(t))g(\tau_z(t))$ gives the product rule $\partial^j(fg)=\sum_{\ell=0}^{j} (\partial^\ell f)(\partial^{j-\ell}g).$ Moreover, since $\sigma_u$ and $\tau_z$ commute, we have $\partial^j(f\circ\sigma_u)(t) =(\partial^j f)(\sigma_u(t)).$

For any $x\in G$ at which $f$ has no pole, we have
\[
    \ord_x f\geq s
    \quad\Longleftrightarrow\quad
    (\partial^j f)(x)=0
    \quad\text{for all }0\leq j<s.
\]
Indeed, $\tau_z(x)-x=z$ in the additive case and $\tau_z(x)-x=xz$ in the multiplicative case, where $x\neq 0$. Thus, in both cases, the multiplicity of $x$ as a zero of $f(t)$ equals the order of vanishing of $f(\tau_z(x))$ at $z=0$.

If $f(t)=A(t)/B(t)$ with $\deg A,\deg B\leq D$, then for every nonnegative integer $j$, we can write $\partial^j f(t)=\frac{A_j(t)}{B(t)^{j+1}}$ where $\deg A_j\leq(j+1)D.$ To see this, applying the product rule to $A=Bf$ gives $B\partial^j f=\partial^j A-\sum_{\ell=0}^{j-1} (\partial^\ell f)(\partial^{j-\ell}B).$ Since $\partial^j A$ and $\partial^j B$ have degree at most $D$ for every $j\geq 0$, the required denominator and numerator degree bounds follow by induction on $j$.

Finally, define the derivation
\[
    \mathcal{D}:=\partial^1=
    \begin{cases}
        d/dt,&\text{in the additive case},\\
        t\,d/dt,&\text{in the multiplicative case}.
    \end{cases}
\]
Unlike $\partial^j$, the notation $\mathcal{D}^j$ means applying the derivation $\mathcal{D}$ successively $j$ times. For every $1\leq j<p$, we have
\[
    j!\partial^j f=
    \begin{cases}
        \mathcal{D}^j f,&\text{in the additive case},\\
        \mathcal{D}(\mathcal{D}-1)\cdots(\mathcal{D}-j+1)f,
        &\text{in the multiplicative case}.
    \end{cases}
\]
In particular, for $j<p$, each $\partial^j f$ is an $\F_p$-linear combination of $f,\mathcal{D}f,\ldots,\mathcal{D}^j f$. We also have
\[
    \mathcal{D}U=
    \begin{cases}
        -1,&\text{in the additive case},\\
        -1-U,&\text{in the multiplicative case}.
    \end{cases}
\]

\section{List Decoding of Reed-Solomon Codes up to Capacity}\label{sec:RS-list-decoding}
In this section, we prove Theorem~\ref{thm:RS-list-decoding}. Let $E=\{x_1,\ldots,x_n\}$ and let $R,\eps,k,L$, and $\cC$ be as in the theorem. Fix a shift set $S$ satisfying condition (i) or (ii), and recall that $E'=E+S$ in the additive case and $E'=ES$ in the multiplicative case. We first prove the average-radius list decoding bound and then discuss the deterministic list decoding algorithm.

\subsection{From agreements to linear constraints}

Suppose for contradiction that $\cC$ is not $(1-k/n-\eps,L)$ average-radius list-decodable. Then there exist a received word $\by=(y_1,\ldots,y_n)\in\F_p^n$ and a set $\cL=\{f_0,\ldots,f_L\}$ of $L+1$ distinct polynomials in $\F_p[t]$ of degree less than $k$, such that $\sum_{f\in\cL}\abs{\{i\in[n]:f(x_i)=y_i\}}\geq (L+1)(k+\eps n).$

For any $T\subseteq\cL$ and $i\in[n]$, define $T_i=\{f\in T:f(x_i)=y_i\}.$ We define the number of extra agreements of $T$ as $A(T)=\sum_{i=1}^{n}(\abs{T_i}-1)_+,$ where $(u)_+=\max\{u,0\}$. By definition, the total number of agreements of $T$ with $\by$ satisfies $\sum_{i=1}^{n}\abs{T_i}\leq n+A(T).$

\begin{lemma}\label{lem:extra-agreements}
Let $\eta=\frac{1}{4}\left(\eps-\frac{1-R}{L+1}\right)>0.$ If $A(\cL)\leq L(k+\eta n)$, then $\frac{1}{L+1}\sum_{i=1}^{n}\abs{\cL_i}<k+\eps n.$
\end{lemma}

\begin{proof}
By the definition of $A(\cL)$, we have
\[
    \begin{aligned}
    \frac{1}{L+1}\sum_{i=1}^{n}\abs{\cL_i}&\leq \frac{n+A(\cL)}{L+1}
    \leq \frac{n+L(k+\eta n)}{L+1}\leq k+\frac{n-k}{L+1}+\eta n \\&\leq k+(\eps-3\eta)n+1<k+\eps n,
    \end{aligned}
\]
where the last two inequalities follow from the definitions of $k$ and $\eta$ and the assumption that $n$ is sufficiently large.
\end{proof}

By Lemma~\ref{lem:extra-agreements}, we must have $A(\cL)>L(k+\eta n).$ In what follows, we assume this inequality and show that it cannot hold.

Choose a subset $\mathcal{F}\subseteq\cL$ and, after relabeling, write $\mathcal{F}=\{f_0,\ldots,f_a\}$ such that
\[
    w=\frac{A(\mathcal{F})}{a}=\max_{T\subseteq\cL,\ \abs{T}\geq 2}\frac{A(T)}{\abs{T}-1}.
\]
Then $A(\mathcal{F})=aw$ and $A(T)\leq (\abs{T}-1)w$ for every nonempty subset $T\subseteq\mathcal{F}$. Moreover, $A(\cL)\leq Lw$. Since $A(\cL)>L(k+\eta n)$, we have $w>k+\eta n$. In what follows, we assume that $w>k+\eta n$ and derive a contradiction.

Define the polynomial vector $\mathbf{g}(t)=(f_1(t)-f_0(t),\ldots,f_a(t)-f_0(t))^\top$. Since the polynomials in $\mathcal{F}$ are distinct and have degree less than $k$, we have $\mathbf{g}\neq\mathbf{0}$ and $\deg\mathbf{g}<k$.

Let $\be_1,\ldots,\be_a$ be the standard unit row vectors in $\F_p^a$ and let $\be_0=\mathbf{0}$. For each $i\in[n]$, define the linear space $A_i=\spa_{\F_p}\{\be_j-\be_\ell:f_j,f_\ell\in\mathcal{F}_i\}.$ In the rest of the proof, we use $A_i$ to denote a matrix whose rows form a basis of this space.

\begin{lemma}\label{lem:linear-constraints}
For each $i\in[n]$, we have $A_i\mathbf{g}(x_i)=\mathbf{0}$ and $\rank(A_i)=(\abs{\mathcal{F}_i}-1)_+$. In particular, $\sum_{i=1}^{n}\rank(A_i)=A(\mathcal{F})=aw>a(k+\eta n).$
\end{lemma}

\begin{proof}
For any $f_j,f_\ell\in\mathcal{F}_i$, we have $(\be_j-\be_\ell)\mathbf{g}(x_i)=f_j(x_i)-f_\ell(x_i)=0.$ Hence $A_i\mathbf{g}(x_i)=\mathbf{0}$.

If $\mathcal{F}_i=\emptyset$, then $\rank(A_i)=0$. Otherwise, fix $f_\ell\in\mathcal{F}_i$, choosing $f_0$ whenever it belongs to $\mathcal{F}_i$. The vectors $\be_j-\be_\ell$ for $f_j\in\mathcal{F}_i\setminus\{f_\ell\}$ are linearly independent and span $A_i$. Thus $\rank(A_i)=(\abs{\mathcal{F}_i}-1)_+$. Summing over all $i\in[n]$ gives the desired result.
\end{proof}

By Lemma~\ref{lem:linear-constraints}, our problem reduces to showing that no such vector $\mathbf{g}(t)$ can satisfy
\[
    \deg\mathbf{g}<k,\qquad A_i\mathbf{g}(x_i)=\mathbf{0}\ \text{for all }i\in[n],\qquad \sum_{i=1}^{n}\rank(A_i)>a(k+\eta n).
\]

\subsection{Reduction to a root distribution bound}

It is difficult to study $\mathbf{g}(t)$ directly. Instead, we consider all polynomial vectors satisfying the same linear constraints and define the $\F_p[t]$-module
\[
    M:=\{\bh(t)\in\F_p[t]^a:A_i\bh(x_i)=\mathbf{0}\text{ for all }i\in[n]\}.
\]
In particular, $\mathbf{g}(t)\in M$.

\begin{lemma}\label{lem:module-rank}
$M$ is a free $\F_p[t]$-module of rank $a$.
\end{lemma}

\begin{proof}
Since $M$ is a submodule of $\F_p[t]^a$ and $\F_p[t]$ is a principal ideal domain, $M$ is free and has rank at most $a$.

Let $P(t)=\prod_{i=1}^{n}(t-x_i)$. Since $P(x_i)=0$ for every $i\in[n]$, we have $A_i(P(x_i)\be_j^\top)=A_i\mathbf{0}=\mathbf{0}$ for every $j\in[a]$. Hence $P(t)\be_j^\top\in M$ for every $j\in[a]$.

Suppose that $\sum_{j=1}^{a}c_j(t)P(t)\be_j^\top=\mathbf{0}$ for some $c_1(t),\ldots,c_a(t)\in\F_p[t]$. By considering the $j$-th coordinate, we obtain $c_j(t)P(t)=0$. Since $P(t)\neq 0$, we have $c_j(t)=0$ for every $j\in[a]$. Thus these $a$ polynomial vectors are linearly independent over $\F_p[t]$, and consequently $M$ has rank $a$.
\end{proof}

\paragraph{A reduced basis of $M$.}
Using Lemmas~\ref{lem:reduced-basis} and~\ref{lem:degree-sum}, we now show that $M$ has a reduced basis satisfying an additional bound on the degrees of its entries.

\begin{lemma}\label{lem:basis-of-M}
The module $M$ has a reduced basis $\bb_1(t),\ldots,\bb_a(t)$ over $\F_p[t]$. Write $B(t)=(\bb_1(t),\ldots,\bb_a(t))\in\F_p[t]^{a\times a}$ and $d_j=\deg\bb_j$ for $j\in[a]$, where $d_1\leq\cdots\leq d_a\leq n$. Then the following properties hold:
\begin{enumerate}[label=(\roman*)]
    \item $\displaystyle\sum_{j=1}^{a}d_j=\sum_{i=1}^{n}\rank(A_i)=aw$.
    \item For every nonzero polynomial vector $\bc=(c_1,\ldots,c_a)^\top\in\F_p[t]^a$,
    \[
        \deg(B\bc)=\max_{j:c_j\neq 0}\{d_j+\deg c_j\}.
    \]
    \item After a suitable permutation of the rows of $B$, we have $\deg B_{ij}\leq\min\{d_i,d_j\}$ for all $i,j\in[a]$.
\end{enumerate}
\end{lemma}

\begin{proof}
By Lemma~\ref{lem:reduced-basis}, $M$ has a reduced basis $\bb_1,\ldots,\bb_a$ satisfying (ii). Recall that the $a$ polynomial vectors $P(t)\be_j^\top$, $j\in[a]$, belong to $M$, have degree $n$, and are linearly independent over $\F_p[t]$. By (ii), these vectors can be expressed using only the basis vectors of degree at most $n$. Hence $d_j\leq n$ for every $j\in[a]$.

For arbitrary vectors $\mathbf{u}_i\in\F_p^{\rank(A_i)}$, $i\in[n]$, we can choose $\mathbf{v}_i\in\F_p^a$ such that $A_i\mathbf{v}_i=\mathbf{u}_i$, since each $A_i$ has full row rank. By Lagrange interpolation, there exists $\bh(t)\in\F_p[t]^a$ satisfying $\bh(x_i)=\mathbf{v}_i$ for all $i\in[n]$. Thus $A_i\bh(x_i)=\mathbf{u}_i$ for all $i\in[n]$, showing that the $\sum_{i=1}^{n}\rank(A_i)$ linear equations defining $M$ are linearly independent. Property (i) then follows from Lemmas~\ref{lem:degree-sum} and~\ref{lem:linear-constraints}.

We next modify the basis to satisfy (iii) while preserving its column degrees and reduced basis property.

First, recall that a basis is reduced if and only if its leading coefficient vectors are linearly independent. Indeed, if these vectors are linearly dependent, multiplying each $\bb_j$ by $t^{d_a-d_j}$ and taking the same nontrivial linear combination gives a polynomial vector of degree less than $d_a$, contradicting (ii). Conversely, suppose that the leading coefficient vectors are linearly independent. For any nonzero polynomial vector $\bc$, let $d=\max_{j:c_j\neq 0}\{d_j+\deg c_j\}$. The coefficient of $t^d$ in $B\bc$ is a nontrivial linear combination of the leading coefficient vectors of those $\bb_j$ with $d_j+\deg c_j=d$. Hence this coefficient is nonzero, giving $\deg(B\bc)=d$.

Order the monomials of a polynomial vector first by degree and then by coordinate index. For each $j\in[a]$, let $\ell_j$ be the largest coordinate index at which $\bb_j$ has degree $d_j$.

Suppose that for some $i\neq j$, the $\ell_i$-th entry of $\bb_j$ has degree $d\geq d_i$. Replace $\bb_j$ by $\bb_j-\lambda t^{d-d_i}\bb_i,$ where $\lambda\in\F_p^\times$ is chosen to cancel the leading term of the $\ell_i$-th entry of $\bb_j$.

This operation preserves the basis. Since $d\leq d_j$, if $d<d_j$, the leading coefficient vector of $\bb_j$ remains unchanged. If $d=d_j$, we subtract $\lambda$ times the leading coefficient vector of $\bb_i$ from that of $\bb_j$. In either case, the leading coefficient vectors remain linearly independent. Hence the new basis is reduced and has the same column degrees.

By the choice of $\ell_i$, this operation cancels a monomial and changes only smaller monomials. Thus, if we record the presence of each monomial in decreasing order, the resulting binary sequence strictly decreases lexicographically. Since all column degrees are at most $n$, repeating these operations must terminate.

At termination, $\ell_1,\ldots,\ell_a$ are distinct. Otherwise, if $\ell_i=\ell_j$ and $d_i\leq d_j$, another operation would be possible. Moreover, the $\ell_i$-th entry of $\bb_j$ has degree less than $d_i$ for $i\neq j$ and degree $d_i$ for $i=j$. Permuting the rows so that $\ell_i$ becomes the $i$-th row, we obtain $\deg B_{ij}\leq d_i$ for all $i,j\in[a]$. Since the $j$-th column has degree $d_j$, we conclude that $\deg B_{ij}\leq\min\{d_i,d_j\}$.
\end{proof}

By relabeling $f_1,\ldots,f_a$ according to the row permutation in Lemma~\ref{lem:basis-of-M}(iii), we may assume that $\deg B_{ij}\leq\min\{d_i,d_j\}$ for all $i,j\in[a]$. Since $\mathbf{g}\in M$ and $\mathbf{g}\neq\mathbf{0}$, we can write $\mathbf{g}=B\bc$ for some nonzero polynomial vector $\bc=(c_1,\ldots,c_a)^\top\in\F_p[t]^a$. By Lemma~\ref{lem:basis-of-M}(ii), we have $d_1\leq\deg\mathbf{g}<k$. Moreover, by Lemma~\ref{lem:basis-of-M}(i), we have $\sum_{j=1}^{a}d_j=aw>a(k+\eta n)$, which implies $d_a>k+\eta n$. We next find a sufficiently large gap between two consecutive column degrees.

\begin{lemma}\label{lem:degree-gap}
There exists an integer $r\in[a-1]$ such that $ d_r\leq k+\frac{\eta n}{2},\,d_{r+1}>k$ and $d_{r+1}-d_r>\frac{\eta n}{2a}.$
\end{lemma}

\begin{proof}
Since $d_1<k$ and $d_a>k+\eta n$, the values $d_1,\ldots,d_a$ divide the interval $[k,k+\eta n/2]$ into at most $a-1$ subintervals. At least one of these subintervals has length at least $\eta n/(2(a-1))$ and is contained in $[d_r,d_{r+1}]$ for some $r\in[a-1]$. Therefore, $d_r\leq k+\eta n/2$, $d_{r+1}>k$, and $d_{r+1}-d_r\geq\eta n/(2(a-1))>\eta n/(2a)$.
\end{proof}

Define $V_0(t)=(\bb_1(t),\ldots,\bb_r(t))\in\F_p[t]^{a\times r}.$ Since $d_j\geq d_{r+1}>k$ for every $j>r$ and $\deg\mathbf{g}<k$, Lemma~\ref{lem:basis-of-M}(ii) implies that $c_j=0$ for every $j>r$. Thus $\mathbf{g}=\sum_{j=1}^{r}c_j\bb_j$, and in particular, $\mathbf{g}$ belongs to the column span of $V_0(t)$ over $\F_p[t]$.

We refer to cases (i) and (ii) of Theorem~\ref{thm:RS-list-decoding} as the additive case and the multiplicative case, respectively. Recall that $E'=E+S$ in the additive case and $E'=ES$ in the multiplicative case. We use $G$ as defined in Section~\ref{subsec:shifts-derivatives}, so that $E\subseteq G$ in both cases.

We will study the zeros of the minors of order $r$ of $V_0(t)$. If $\rank(V_0(z))<r$ for some $z\in G$, then all these minors vanish at $z$. We first remove such common zeros while preserving the column span over $\F_p(t)$.

\begin{lemma}\label{lem:remove-common-zeros}
There exists a polynomial matrix $V(t)\in\F_p[t]^{a\times r}$ such that $\rank(V(z))=r$ for every $z\in G$ and $\mathrm{Col}_{\F_p(t)}(V(t))=\mathrm{Col}_{\F_p(t)}(V_0(t)).$
\end{lemma}

\begin{proof}
We construct $V(t)$ iteratively. Initially, set $V(t)=V_0(t)$. If $\rank(V(z))<r$ at some $z\in G$, proceed as follows. Write $V(t)=(\bv_1(t),\ldots,\bv_r(t))$. Choose a nonzero vector $\bc=(c_1,\ldots,c_r)^\top\in\F_p^r$ such that $V(z)\bc=\mathbf{0}$. After permuting the columns of $V(t)$ and the corresponding entries of $\bc$, and scaling $\bc$, we may assume that $c_r=1$.

Replace the last column $\bv_r(t)$ by $\sum_{j=1}^{r}c_j\bv_j(t)$, leaving all other columns unchanged. Since $c_r=1$, this is an invertible constant column operation. Since $V(z)\bc=\mathbf{0}$, every entry of the new last column vanishes at $z$ and is therefore divisible by $t-z$. Dividing this column by $t-z$, we obtain
\[
    V_{\mathrm{new}}(t)=\left(\bv_1(t),\ldots,\bv_{r-1}(t),\frac{\sum_{j=1}^{r}c_j\bv_j(t)}{t-z}\right).
\]
Thus $V_{\mathrm{new}}(t)$ is a polynomial matrix. Since both operations are invertible over $\F_p(t)$, we have $\mathrm{Col}_{\F_p(t)}(V_{\mathrm{new}}(t))=\mathrm{Col}_{\F_p(t)}(V(t))$. We then replace $V(t)$ by $V_{\mathrm{new}}(t)$ and repeat the above procedure whenever $\rank(V(z))<r$ for some $z\in G$.

To see why this process terminates, note that an invertible constant column operation multiplies every minor of order $r$ by a nonzero constant, whereas dividing one column by $t-z$ divides every such minor by $t-z$. Hence the degree of every nonzero minor of order $r$ decreases by exactly one in each step.

The columns of $V_0(t)$ are linearly independent over $\F_p(t)$. Since the column space remains unchanged, there is always at least one nonzero minor of order $r$. The maximum degree of these nonzero minors is therefore a nonnegative integer that decreases by one in each step. Consequently, the process must terminate after finitely many steps. The resulting matrix $V(t)$ satisfies $\rank(V(z))=r$ for every $z\in G$ and $\mathrm{Col}_{\F_p(t)}(V(t))=\mathrm{Col}_{\F_p(t)}(V_0(t))$.
\end{proof}

Let $D_0$ and $D$ be the maximum degrees of the nonzero minors of order $r$ of $V_0(t)$ and $V(t)$, respectively.

\begin{lemma}\label{lem:degree-rank-bound}
We have 
\begin{equation}\label{eq:degree-rank-upper-bound}
    D+\sum_{i=1}^{n}\rank(A_iV(x_i))\leq D_0\leq\sum_{j=1}^{r}d_j\leq r(k+\eta n/2).
\end{equation}
\end{lemma}

\begin{proof}
Since the $j$-th column of $V_0(t)$ has degree $d_j$, every product in the determinant expansion of a minor of order $r$ has degree at most $\sum_{j=1}^{r}d_j$. Hence $D_0\leq\sum_{j=1}^{r}d_j\leq rd_r\leq r(k+\eta n/2)$.

To prove the first inequality, consider the construction of $V(t)$ in Lemma~\ref{lem:remove-common-zeros}. Each step consists of invertible constant column operations followed by dividing the last column by $t-z$ for some $z\in G$.

The constant column operations preserve the rank of $A_iV(x_i)$ for every $i\in[n]$. If $x_i\neq z$, dividing the last column by $t-z$ multiplies the last column of $A_iV(x_i)$ by the nonzero scalar $(x_i-z)^{-1}$, so its rank remains unchanged. If $x_i=z$, only the last column of $A_iV(x_i)$ changes, so its rank increases by at most one. Since the evaluation points are distinct, each step increases the sum of these ranks by at most one.

Initially, $A_iV_0(x_i)=\mathbf{0}$ for every $i\in[n]$, since all columns of $V_0(t)$ belong to $M$. Moreover, as shown in the proof of Lemma~\ref{lem:remove-common-zeros}, the constant column operations multiply each minor of order $r$ by a nonzero constant, while dividing the last column by $t-z$ divides each minor by $t-z$. Thus every nonzero minor remains nonzero and its degree decreases by exactly one. Consequently, the maximum degree of the nonzero minors also decreases by exactly one in each step. Thus the process consists of exactly $D_0-D$ steps, and we obtain $\sum_{i=1}^{n}\rank(A_iV(x_i))\leq D_0-D,$ which completes the proof.
\end{proof}

\paragraph{Bounding the rank loss.}
By Lemma~\ref{lem:degree-rank-bound}, we have obtained the upper bound~\ref{eq:degree-rank-upper-bound}. Our next goal is to prove that
\begin{equation}\label{eq:degree-rank-lower-bound}
    D+\sum_{i=1}^{n}\rank(A_iV(x_i))\geq rw-o(n).
\end{equation}
Since $w>k+\eta n$, these two inequalities contradict each other for sufficiently large $n$.

Note that the rank may decrease in two steps:
\[
    \sum_{i=1}^{n}\rank(A_i)
    \geq \sum_{i=1}^{n}\rank_{\F_p(t)}(A_iV(t))
    \geq \sum_{i=1}^{n}\rank(A_iV(x_i)).
\]
The first decrease occurs when we multiply $A_i$ by $V(t)$, and the second occurs when we evaluate $A_iV(t)$ at $x_i$. Since $\sum_{i=1}^{n}\rank(A_i)=aw$, to prove \eqref{eq:degree-rank-lower-bound}, it suffices to show that the total rank loss in these two steps is at most $(a-r)w+D+o(n)$.

Let $\bv(t)\in\F_p[t]^{\binom{a}{r}}$ be the column vector consisting of all minors of order $r$ of $V(t)$, arranged in an arbitrary order. Since we consider all linear combinations of these minors, their ordering does not matter.

\begin{lemma}[Rank Loss Lemma]\label{lem:rank-loss}
Suppose that for every $\bc\in\F_p^{\binom{a}{r}}$ with $\bc^\top\bv(t)\neq 0$, we have $\sum_{i=1}^{n}\min\{r,\ord_{x_i}(\bc^\top\bv(t))\}\leq D_*.$ Then
\[
    \sum_{i=1}^{n}\rank(A_iV(x_i))\geq rw-\frac{a+1}{2}D_*.
\]
\end{lemma}

\begin{proof}
The proof of Lemma~\ref{lem:rank-loss} is given in Section~\ref{sec:rank-loss}.
\end{proof}

By the definition of $D$, every nonzero linear combination $\bc^\top\bv(t)$ has degree at most $D$. However, to obtain the desired rank bound, we need the following stronger bound on its roots among the evaluation points:
\begin{equation}\label{eq:root-distribution}
    \sum_{i=1}^{n}\min\{r,\ord_{x_i}(\bc^\top\bv(t))\}\leq\frac{\abs{E'}}{\abs{G}}D+o(n).
\end{equation}
Since $a\leq L$, the field size condition in Theorem~\ref{thm:RS-list-decoding} implies that $(a+1)\abs{E'}/(2\abs{G})\leq 1+o(1)$. Thus, by Lemma~\ref{lem:rank-loss} and $D=O(n)$, inequality \eqref{eq:root-distribution} gives $\sum_{i=1}^{n}\rank(A_iV(x_i))\geq rw-D-o(n),$ which is exactly the desired bound. We next prove \eqref{eq:root-distribution}.

We next reduce the problem of bounding the roots of $\bc^\top\bv(t)$ to that of bounding the roots of a rational function. Let $h=\binom{a}{r}$.

\begin{lemma}\label{lem:nonzero-denominator}
There exists a vector $\bc'\in\F_p^h$ such that $(\bc')^\top\bv(z)\neq 0$ for every $z\in G$.
\end{lemma}

\begin{proof}
Since $\rank(V(z))=r$ for every $z\in G$, we have $\bv(z)\neq\mathbf{0}$. Hence, for each $z\in G$, the equation $(\bc')^\top\bv(z)=0$ defines a hyperplane in $\F_p^h$ containing exactly $p^{h-1}$ elements. Since all these hyperplanes contain the zero vector and $\abs{G}\leq p$, their union contains at most $1+\abs{G}(p^{h-1}-1)\leq 1+p(p^{h-1}-1)<p^h$ elements. Therefore, these hyperplanes do not cover $\F_p^h$, and any vector $\bc'$ outside their union satisfies the desired condition.
\end{proof}

Fix a vector $\bc'$ satisfying Lemma~\ref{lem:nonzero-denominator}. For any $\bc\in\F_p^h$ with $\bc^\top\bv(t)\neq 0$, define the rational function
\[
    f(t)=\frac{\bc^\top\bv(t)}{(\bc')^\top\bv(t)}\in\F_p(t).
\]
By the definition of $D$, both the numerator and the denominator of $f(t)$ have degree at most $D$. Since $(\bc')^\top\bv(z)\neq 0$ for every $z\in G$, the rational function $f(t)$ has no poles on $G$ and satisfies $\ord_z f=\ord_z(\bc^\top\bv(t))$ for every $z\in G$. Therefore, to prove \eqref{eq:root-distribution}, it suffices to show that
\[
    \sum_{i=1}^{n}\min\{r,\ord_{x_i}f\}\leq\frac{\abs{E'}}{\abs{G}}D+o(n).
\]

\subsection{An algebraic differential equation}
It is difficult to study the root distribution of $f(t)$ directly. Our approach is to first show that $f(t)$ satisfies an algebraic differential equation whose order and degree are independent of $n$. By the definition of $f(t)$, we have $\bv(t)^\top(\bc-\bc'f(t))=0$, and hence $\bc-\bc'f(t)\in\ker(\bv(t)^\top).$

Instead of constructing an algebraic differential equation for $f(t)$ directly, we seek a nonzero polynomial $P_0(X,\bY_0,\ldots,\bY_b)$ over $\F_p$, where $X$ is a scalar variable, each $\bY_j$ is a vector of $h$ variables, and $b\geq\max\{a,h\}$ is a sufficiently large integer depending only on $a$ and $\eta$. We require that every $\mathbf{q}(t)\in\ker(\bv(t)^\top)\subseteq\F_p(t)^h$ satisfies
\[
    P_0(U(t),\mathbf{q}(t),\partial^1\mathbf{q}(t),\ldots,\partial^b\mathbf{q}(t))=0,
\]
where $U(t)$ and $\partial^j$ are as defined in Section~\ref{subsec:shifts-derivatives}.

Moreover, we require that $\deg_X P_0\leq b^2$ and $\deg_{\bY_0,\ldots,\bY_b}P_0\leq b^2$. Using the fact that $\bc-\bc'f(t)\in\ker(\bv(t)^\top)$, we will derive a nonzero algebraic differential equation for $f(t)$.

\paragraph{A basis of the kernel.}

To construct $P_0$, we first find a suitable basis of $\ker(\bv(t)^\top)$. Let $I_1,\ldots,I_h$ be all $(a-r)$-subsets of $[a]$, where $I_1=\{r+1,\ldots,a\}$. By reordering the entries of $\bv(t)$ and the corresponding entries of $\bc$ and $\bc'$, we may assume that the $s$-th entry of $\bv(t)$ is $\det V_{[a]\setminus I_s,[r]}(t)$.

For each $j\in[h]$, define a polynomial vector $\mathbf{u}_j(t)\in\F_p[t]^h$ whose $s$-th entry is
\[
    (\mathbf{u}_j(t))_s=(-1)^{\sum_{i\in I_s}i+\sum_{i=r+1}^{a}i}\det B_{I_s,I_j}(t).
\]

\begin{lemma}\label{lem:kernel-basis}
The vectors $\mathbf{u}_2(t),\ldots,\mathbf{u}_h(t)$ form a basis of $\ker(\bv(t)^\top)$ over $\F_p(t)$.
\end{lemma}

\begin{proof}
We first show that $\mathbf{u}_j(t)\in\ker(\bv(t)^\top)$ for every $j\in\{2,\ldots,h\}$. By Theorem~\ref{thm:laplace-expansion}, expanding along the last $a-r$ columns gives $\bv(t)^\top\mathbf{u}_j(t)=\det\bigl(V(t)\mid B_{[a],I_j}(t)\bigr).$ Since $I_j\neq I_1=\{r+1,\ldots,a\}$, there exists an index $i\in I_j\cap[r]$. Thus, $B_{[a],I_j}(t)$ contains the column $\bb_i(t)$, which belongs to $\mathrm{Col}_{\F_p(t)}(V(t))$. Hence the columns of $(V(t)\mid B_{[a],I_j}(t))$ are linearly dependent over $\F_p(t)$, and the above determinant is zero.

We next show that $\mathbf{u}_1(t),\ldots,\mathbf{u}_h(t)$ are linearly independent over $\F_p(t)$. Since $B(t)$ is invertible over $\F_p(t)$, Theorem~\ref{thm:cauchy-binet} gives, for every $s,j\in[h]$,
\[
    \begin{aligned}
        \sum_{q=1}^{h}\det B_{I_s,I_q}(t)\det\bigl((B(t)^{-1})_{I_q,I_j}\bigr)
        &=\det\bigl((B(t)B(t)^{-1})_{I_s,I_j}\bigr)=\begin{cases}
            1, & s=j,\\
            0, & s\neq j.
        \end{cases}
    \end{aligned}
\]
Thus the $h\times h$ matrix with entries $\det B_{I_s,I_j}(t)$ is invertible over $\F_p(t)$. The matrix $(\mathbf{u}_1(t),\ldots,\mathbf{u}_h(t))$ is obtained from this matrix by multiplying each row by $1$ or $-1$, so it is also invertible.

Since $\bv(t)\neq\mathbf{0}$, the dimension of $\ker(\bv(t)^\top)$ over $\F_p(t)$ is $h-1$. As $\mathbf{u}_2(t),\ldots,\mathbf{u}_h(t)\in \ker(\bv(t)^\top)$ are $h-1$ linearly independent vectors, they form a basis.
\end{proof}

For each $s\in[h]$, define $K_s=\max_{2\leq j\leq h}\deg(\mathbf{u}_j(t))_s,$ where we set $K_s=0$ if all these entries are zero. We next show that, for each evaluation point $x_i$, there exist an invertible constant matrix $C_i$ and nonnegative integers $\mu_{i,1},\ldots,\mu_{i,h}$ such that the $s$-th entry of $C_i\mathbf{u}_j(t)$ vanishes at $x_i$ with multiplicity at least $\mu_{i,s}$ for every $j\in\{2,\ldots,h\}$. Moreover, the sum of these multiplicities over all $i\in[n]$ and $s\in[h]$ exceeds $\sum_{s=1}^h K_s$ by at least $d_{r+1}-d_r$.

\begin{lemma}\label{lem:degree-margin}
For each $i\in[n]$, there exist an invertible matrix $C_i\in\F_p^{h\times h}$ and nonnegative integers $\mu_{i,1},\ldots,\mu_{i,h}$ such that $(t-x_i)^{\mu_{i,s}}\mid (C_i\mathbf{u}_j(t))_s$ for every $s\in[h]$ and $j\in\{2,\ldots,h\}$. Moreover,
\[
    \sum_{i=1}^n\sum_{s=1}^h\mu_{i,s}-\sum_{s=1}^h K_s
    \geq d_{r+1}-d_r>\frac{\eta n}{2a}.
\]
\end{lemma}

\begin{proof}
We first bound $\sum_{s=1}^h K_s$ from above. By property (iii) of Lemma~\ref{lem:basis-of-M}, we have $\deg B_{i,j}\leq\min\{d_i,d_j\}$ for all $i,j\in[a]$. Since each term in the determinant expansion is a product of exactly one entry from each row and each column, we have
\[
    \deg(\mathbf{u}_j(t))_s=\deg\det B_{I_s,I_j}(t)
    \leq\min\left\{\sum_{\ell\in I_s}d_\ell,\sum_{\ell\in I_j}d_\ell\right\}.
\]
In particular, $K_s\leq\sum_{\ell\in I_s}d_\ell$ for every $s\in[h]$.

For $s=1$, we can obtain a stronger bound. Recall that $I_1=\{r+1,\ldots,a\}$. For each $j\in\{2,\ldots,h\}$, the set $I_j$ is obtained from $I_1$ by replacing at least one index in $\{r+1,\ldots,a\}$ with an index in $[r]$. Since $d_1\leq\cdots\leq d_a$, each such replacement decreases the sum of the corresponding degrees by at least $d_{r+1}-d_r$. It follows that $K_1\leq\sum_{\ell\in I_1}d_\ell-(d_{r+1}-d_r).$ Since each index in $[a]$ belongs to exactly $\binom{a-1}{a-r-1}$ of the sets $I_1,\ldots,I_h$, summing the above bounds over all $s\in[h]$ gives
\[
    \sum_{s=1}^h K_s
    \leq\binom{a-1}{a-r-1}\sum_{\ell=1}^a d_\ell-(d_{r+1}-d_r).
\]

We next construct $C_i$ and $\mu_{i,1},\ldots,\mu_{i,h}$ satisfying the required divisibility conditions. For each $i\in[n]$, since $A_i$ has full row rank, we can extend its rows to a basis of $\F_p^a$ to obtain an invertible matrix $P_i\in\F_p^{a\times a}$ whose first $\rank(A_i)$ rows are the rows of $A_i$. Since $A_iB(x_i)=\mathbf{0}$, every entry in the first $\rank(A_i)$ rows of $P_iB(t)$ is divisible by $t-x_i$.

For each $s\in[h]$, let $\mu_{i,s}=\abs{I_s\cap[\rank(A_i)]}$. Then the submatrix $(P_iB(t))_{I_s,I_j}$ contains $\mu_{i,s}$ rows whose entries are all divisible by $t-x_i$. Factoring out $t-x_i$ from each of these rows, we obtain $(t-x_i)^{\mu_{i,s}}\mid\det\bigl((P_iB(t))_{I_s,I_j}\bigr)$ for every $j\in[h]$.

Define $C_i\in\F_p^{h\times h}$ by
\[
    (C_i)_{s,\ell}=(-1)^{\sum_{\nu\in I_\ell}\nu+\sum_{\nu=r+1}^a\nu}\det\bigl((P_i)_{I_s,I_\ell}\bigr),
    \qquad s,\ell\in[h].
\]
Since $P_iP_i^{-1}=I_a$, by Theorem~\ref{thm:cauchy-binet}, for every $s,j\in[h]$, we have
\[
    \sum_{\ell=1}^h\det\bigl((P_i)_{I_s,I_\ell}\bigr)\det\bigl((P_i^{-1})_{I_\ell,I_j}\bigr)
    =\det\bigl((P_iP_i^{-1})_{I_s,I_j}\bigr)
    =\begin{cases}
        1, & s=j,\\
        0, & s\neq j.
    \end{cases}
\]
Thus the $h\times h$ matrix whose $(s,j)$-th entry is $\det\bigl((P_i)_{I_s,I_j}\bigr)$ is invertible. Since $C_i$ is obtained from this matrix by multiplying each column by a sign, it is also invertible. By the definitions of $C_i$ and $\mathbf{u}_j(t)$ and Theorem~\ref{thm:cauchy-binet}, we have
\[
\begin{aligned}
    (C_i\mathbf{u}_j(t))_s
    &=\sum_{\ell=1}^h
    \left((-1)^{\sum_{\nu\in I_\ell}\nu+\sum_{\nu=r+1}^a\nu}\right)^2
    \det\bigl((P_i)_{I_s,I_\ell}\bigr)\det B_{I_\ell,I_j}(t)\\
    &=\sum_{\ell=1}^h\det\bigl((P_i)_{I_s,I_\ell}\bigr)\det B_{I_\ell,I_j}(t)=\det\bigl((P_iB(t))_{I_s,I_j}\bigr).
\end{aligned}
\]
This proves the required divisibility conditions.

It remains to compute $\sum_{i=1}^n\sum_{s=1}^h\mu_{i,s}$. By the definition of $\mu_{i,s}$, summing over all $s\in[h]$ counts each index in $[\rank(A_i)]$ exactly $\binom{a-1}{a-r-1}$ times. Hence $\sum_{s=1}^h\mu_{i,s}=\binom{a-1}{a-r-1}\rank(A_i)$. Summing over all $i\in[n]$, we obtain
\[
    \sum_{i=1}^n\sum_{s=1}^h\mu_{i,s}
    =\binom{a-1}{a-r-1}\sum_{i=1}^n\rank(A_i)
    =\binom{a-1}{a-r-1}\sum_{\ell=1}^a d_\ell,
\]
where the last equality follows from property (i) of Lemma~\ref{lem:basis-of-M}. Combining this equality with the upper bound on $\sum_{s=1}^h K_s$ gives
\[
    \sum_{i=1}^n\sum_{s=1}^h\mu_{i,s}-\sum_{s=1}^h K_s
    \geq d_{r+1}-d_r>\frac{\eta n}{2a},
\]
as desired.
\end{proof}

\paragraph{Interpolation for polynomial vectors.}
We now extend the interpolation method of Brakensiek et al.~\cite{BCP26} to polynomial vectors. Their method constructs a nonzero polynomial in a scalar polynomial and its Hasse derivatives using the agreement conditions at the evaluation points. In our setting, we start with the polynomial vectors $\mathbf{u}_2(t),\ldots,\mathbf{u}_h(t)$, whose $s$-th entries have degree at most $K_s$ and satisfy $(t-x_i)^{\mu_{i,s}}\mid(C_i\mathbf{u}_j(t))_s$. Our goal is to construct a polynomial relation satisfied by every vector in their $\F_p(t)$-span together with its derivatives.

Lemma~\ref{lem:degree-margin} shows that the total number of these vanishing conditions exceeds the sum of the degree bounds by $\Omega(n)$. Recall that the row space of $A_i$ is determined by $\mathcal{F}_i\subseteq\mathcal{F}$. We may therefore choose the same matrices $A_i$ and $P_i$ whenever the corresponding sets $\mathcal{F}_i$ are identical. Since $C_i$ and $\mu_{i,1},\ldots,\mu_{i,h}$ are determined by $P_i$ and $\rank(A_i)$, and $\mathcal{F}$ has $a+1$ elements, there are at most $2^{a+1}$ distinct tuples $(C_i,\mu_{i,1},\ldots,\mu_{i,h})$.

The interpolation method also uses the shift set $S$ to obtain a polynomial whose dependence on $t$ is only through $U(t)$, with degree bounds independent of $n$. More precisely, we establish the following theorem.

\begin{thm}\label{thm:vector-interpolation}
Let $b\geq\max\{a,h\}$ be a sufficiently large integer depending only on $a$ and $\eta$. For sufficiently large $n$, there exists a nonzero polynomial $P_0(X,\bY_0,\ldots,\bY_b)\in\F_p[X,\bY_0,\ldots,\bY_b],$ where $\bY_j=(Y_{j,1},\ldots,Y_{j,h})^\top$ for each $j\in\{0,\ldots,b\}$, such that $\deg_X P_0\leq b^2$ and $\deg_{\bY_0,\ldots,\bY_b}P_0\leq b^2.$ Moreover, every $\mathbf{q}(t)\in\ker(\bv(t)^\top)$ satisfies
\[
    P_0(U(t),\mathbf{q}(t),\partial^1\mathbf{q}(t),\ldots,\partial^b\mathbf{q}(t))=0.
\]
\end{thm}

\begin{proof}
The proof is given in Appendix~\ref{sec:vector-interpolation}.
\end{proof}

\begin{rmk}
The proof of Theorem~\ref{thm:vector-interpolation} gives an explicit lower bound on $b$. Using $h=\binom{a}{r}\leq 2^a$, it suffices to take $b\geq\ceil{\beta e^{2\beta}}$ where $\beta=\frac{2^{a+2^a+4}a(4a)^{a2^a}}{\eta}.$ In particular, this bound depends only on $a$ and $\eta$, and is independent of $n$.
\end{rmk}

We now use Theorem~\ref{thm:vector-interpolation} to obtain an algebraic differential equation for $f(t)$. Although $\bc-\bc'f(t)\in\ker(\bv(t)^\top)$, substituting this vector into $P_0$ may yield the zero polynomial in the scalar variables. To avoid this, we introduce an additional polynomial vector and extract a nonzero coefficient.

\begin{lemma}\label{lem:ratio-equation}
There exists a nonzero polynomial $P(X,Y_0,\ldots,Y_b)\in\F_p[X,Y_0,\ldots,Y_b]$ satisfying $\deg_X P\leq b^2$ and $\deg_{Y_0,\ldots,Y_b}P\leq b^2$ such that
\[
    P(U(t),f(t),\partial^1 f(t),\ldots,\partial^b f(t))=0.
\]
\end{lemma}

\begin{proof}
Introduce scalar variables $Y_0,\ldots,Y_b$ and $h$-dimensional vectors of independent variables $\mathbf{W}_0,\ldots,\mathbf{W}_b$. Define
\[
    Q(X,Y_0,\ldots,Y_b,\mathbf{W}_0,\ldots,\mathbf{W}_b)=P_0(X,\bc-\bc'Y_0+\mathbf{W}_0,-\bc'Y_1+\mathbf{W}_1,\ldots,-\bc'Y_b+\mathbf{W}_b).
\]
Setting $Y_0=\cdots=Y_b=0$ in $Q$ gives $P_0(X,\bc+\mathbf{W}_0,\mathbf{W}_1,\ldots,\mathbf{W}_b)$. If this polynomial were identically zero, replacing $\mathbf{W}_0$ by $\mathbf{W}_0-\bc$ would give $P_0(X,\mathbf{W}_0,\ldots,\mathbf{W}_b)=0$, contradicting $P_0\neq 0$. Hence $Q$ is nonzero.

Collect the terms of $Q$ with the same monomial in the entries of $\mathbf{W}_0,\ldots,\mathbf{W}_b$, so that the coefficient of each such monomial is a polynomial in $X,Y_0,\ldots,Y_b$. Choose a monomial of minimum total degree in the entries of $\mathbf{W}_0,\ldots,\mathbf{W}_b$ among those with nonzero coefficients, and denote its coefficient by $P(X,Y_0,\ldots,Y_b)$. By the degree bounds on $P_0$, we have $\deg_X P\leq b^2$ and $\deg_{Y_0,\ldots,Y_b}P\leq b^2$.

For any polynomial vector $\mathbf{w}(t)=\sum_{\ell=0}^b\mathbf{w}_\ell t^\ell$ with $\mathbf{w}_0,\ldots,\mathbf{w}_b\in\F_p^h$, define
\[
    f_{\mathbf{w}}(t)=f(t)+\frac{\bv(t)^\top\mathbf{w}(t)}{\bv(t)^\top\bc'}.
\]
By the definition of $f(t)$, we have $\bv(t)^\top(\bc-\bc'f_{\mathbf{w}}(t)+\mathbf{w}(t))=0$. Thus $\bc-\bc'f_{\mathbf{w}}(t)+\mathbf{w}(t)$ belongs to $\ker(\bv(t)^\top)$. Applying Theorem~\ref{thm:vector-interpolation} to this vector and using the definition of $Q$, we obtain $ Q(U(t),f_{\mathbf{w}}(t),\ldots,\partial^b f_{\mathbf{w}}(t),\mathbf{w}(t),\ldots,\partial^b\mathbf{w}(t))=0.$

By the product rule in Section~\ref{subsec:shifts-derivatives}, for every $j\in\{0,\ldots,b\}$, we have
\[
    \partial^j f_{\mathbf{w}}(t)
    =\partial^j f(t)+\sum_{\ell=0}^j
    \partial^{j-\ell}\left(\frac{\bv(t)^\top}{\bv(t)^\top\bc'}\right)\partial^\ell\mathbf{w}(t).
\]
Let $\widetilde Q$ be the polynomial obtained from $Q$ by substituting $X=U(t)$ and
\[
    Y_j=\partial^j f(t)+\sum_{\ell=0}^j
    \partial^{j-\ell}\left(\frac{\bv(t)^\top}{\bv(t)^\top\bc'}\right)\mathbf{W}_\ell,
    \qquad 0\leq j\leq b.
\]
Each $Y_j$ is replaced by a polynomial of degree at most one in the entries of the vectors $\mathbf{W}_0,\ldots,\mathbf{W}_b$. Hence the resulting polynomial $\widetilde Q$ over $\F_p(t)$ has total degree at most $b^2$ in these variables. Moreover, $\widetilde Q(\mathbf{w}(t),\partial^1\mathbf{w}(t),\ldots,\partial^b\mathbf{w}(t))=0$ for every choice of $\mathbf{w}_0,\ldots,\mathbf{w}_b\in\F_p^h$.

We next show that $\widetilde Q$ is identically zero. For each $j\in\{0,\ldots,b\}$, we have $\partial^j\mathbf{w}(t)=\sum_{\ell=j}^b(\partial^j t^\ell)\mathbf{w}_\ell.$ Thus, the linear map from $\mathbf{w}_0,\ldots,\mathbf{w}_b$ to $\mathbf{w}(t),\partial^1\mathbf{w}(t),\ldots,\partial^b\mathbf{w}(t)$ has an upper triangular block matrix with diagonal blocks $(\partial^j t^j)I_h$, $0\leq j\leq b$. Since $\partial^j t^j=1$ in the additive case and $\partial^j t^j=t^j$ in the multiplicative case, all diagonal blocks are invertible over $\F_p(t)$. Hence the linear map is invertible over $\F_p(t)$.

If $\widetilde Q$ were nonzero, substituting this invertible linear map would give a nonzero polynomial over $\F_p(t)$ in the entries of $\mathbf{w}_0,\ldots,\mathbf{w}_b$ of total degree at most $b^2$. However, this polynomial vanishes for every choice of these entries in $\F_p$. Since $p>b^2$ for sufficiently large $n$, applying the univariate root bound successively to each variable shows that this polynomial must be identically zero, a contradiction.

Finally, consider the coefficient of the chosen monomial in $\widetilde Q$. Recall that $\widetilde Q$ is obtained by replacing $X$ with $U(t)$ and each $Y_j$ with $\partial^j f(t)$ plus a linear form in the entries of $\mathbf{W}_0,\ldots,\mathbf{W}_b$. The monomials in these entries are left unchanged, while their coefficients become polynomials in these entries.

Multiplying a monomial by a positive-degree term of its new coefficient increases its total degree. Since the chosen monomial has minimum total degree among all monomials occurring in $Q$, such terms cannot contribute to its coefficient in $\widetilde Q$. Thus this coefficient comes only from multiplying the chosen monomial by the constant term obtained after substituting into its original coefficient $P$. Setting $\mathbf{W}_0=\cdots=\mathbf{W}_b=\mathbf{0}$ in the substitution gives $X=U(t)$ and $Y_j=\partial^j f(t)$ for every $j\in\{0,\ldots,b\}$. Hence the coefficient of the chosen monomial in $\widetilde Q$ is exactly $P(U(t),f(t),\partial^1 f(t),\ldots,\partial^b f(t))$. Since $\widetilde Q$ is identically zero, we obtain $P(U(t),f(t),\partial^1 f(t),\ldots,\partial^b f(t))=0,$ as desired.
\end{proof}

\subsection{Root distribution bound}
We have now reduced the problem of bounding the zeros of a nonzero linear combination $\bc^\top\bv(t)$ to that of bounding the zeros of the rational function $f(t)$. Recall that both the numerator and denominator of $f(t)$ have degree at most $D$, and that $f(t)$ has no poles in $G$. Moreover, by Lemma~\ref{lem:ratio-equation}, $f(t)$ satisfies a nonzero algebraic differential equation with order and degree bounds independent of $n$.

For each $j\in[r]$, let $Z_j=\{z\in G:\ord_z f\geq j\}$. Our next goal is to show that $\frac{\abs{E\cap Z_j}}{\abs{E'}}\leq\frac{\abs{Z_j}}{\abs{G}}+o(1).$ Once this inequality is established, summing over all $j\in[r]$ gives
\[
    \sum_{i=1}^n\min\{r,\ord_{x_i}f\}
    =\sum_{j=1}^r\abs{E\cap Z_j}
    \leq\frac{\abs{E'}}{\abs{G}}\sum_{j=1}^r\abs{Z_j}+o(n)
    \leq\frac{\abs{E'}}{\abs{G}}D+o(n),
\]
where the last inequality follows from the fact that the numerator of $f(t)$ has degree at most $D$. Since $\ord_{x_i}f(t)=\ord_{x_i}(\bc^\top\bv(t))$ for every $i\in[n]$, this gives the required bound on the zeros of $\bc^\top\bv(t)$.

Fix $j\in[r]$ and write $Z=Z_j$. Define $\delta=\frac{\abs{E\cap Z}}{\abs{E'}}-\frac{\abs{Z}}{\abs{G}}.$ We may assume that $\delta>0$, since otherwise the desired inequality already holds.

By the definition of $Z$ and the characterization of root multiplicity using $\partial^j$ in Section~\ref{subsec:shifts-derivatives}, the functions $f,\partial^1f,\ldots,\partial^{j-1}f$ vanish simultaneously at precisely the points of $Z$ in $G$. By the same hyperplane counting argument used to choose $\bc'$, there exists an $\F_p$-linear combination $g(t)$ of these functions whose zero set in $G$ is exactly $Z$. Write $g(t)=g_1(t)/g_2(t)$ in lowest terms and let $d=\max\{\deg g_1,\deg g_2\}$. By the numerator and denominator degree bounds for $\partial^\ell f$ in Section~\ref{subsec:shifts-derivatives}, the functions $f,\partial^1f,\ldots,\partial^{j-1}f$ can be written with a common denominator of degree at most $jD$ and numerators of degree at most $jD$. Hence $d\leq jD\leq jrn$. Moreover, $g_2(t)$ has no zeros in $G$.

To study the growth of vector spaces under multiplication by $g(t)$, we use the derivation $\mathcal{D}$ defined in Section~\ref{subsec:shifts-derivatives}. By the relation between $\partial^\ell$ and $\mathcal{D}^\ell$, the function $g(t)$ is also an $\F_p$-linear combination of $f,\mathcal{D}f,\ldots,\mathcal{D}^{j-1}f$.

Fix an integer $v\geq 2jr+1$ independent of $n$. For each $m\in\{0,\ldots,v\}$, define the $\F_p$-vector space
\[
\begin{aligned}
    H_m:=\;&
    \left\{\frac{e(t)}{g_2(t)^m}:e\in\F_p[t],\ \deg e\leq md\right\}\\
    &\cap
    \left\{Q(U,f,\mathcal{D}f,\ldots,\mathcal{D}^{mv^2}f):
    Q\in\F_p[X,Y_0,\ldots,Y_{mv^2}],\
    \deg Q\leq mv^2\right\}.
\end{aligned}
\]

\begin{lemma}\label{lem:space-inclusion}
For every $m\in\{0,\ldots,v-1\}$, we have $H_m\subseteq H_{m+1}$ and $g(t)H_m\subseteq H_{m+1}$.
\end{lemma}

\begin{proof}
Let $q(t)=\frac{e(t)}{g_2(t)^m} =Q(U,f,\mathcal{D}f,\ldots,\mathcal{D}^{mv^2}f)\in H_m$, where $e(t)\in\F_p[t]$ has degree at most $md$ and $Q\in\F_p[X,Y_0,\ldots,Y_{mv^2}]$ has total degree at most $mv^2$.

Since
\[
    q(t)=\frac{e(t)g_2(t)}{g_2(t)^{m+1}},
    \qquad g(t)q(t)=\frac{e(t)g_1(t)}{g_2(t)^{m+1}},
\]
both functions have denominator $g_2(t)^{m+1}$ and numerator degree at most $(m+1)d$. Moreover, $Q$ can be viewed as a polynomial in $X,Y_0,\ldots,Y_{(m+1)v^2}$ of total degree at most $(m+1)v^2$. Hence $q(t)\in H_{m+1}$.

Recall that $g(t)=\sum_{\ell=0}^{j-1}\lambda_\ell\mathcal{D}^\ell f(t)$ for some $\lambda_0,\ldots,\lambda_{j-1}\in\F_p$. Define
\[
    \widetilde Q(X,Y_0,\ldots,Y_{(m+1)v^2})
    =\left(\sum_{\ell=0}^{j-1}\lambda_\ell Y_\ell\right)
    Q(X,Y_0,\ldots,Y_{mv^2}).
\]
Since $j-1\leq(m+1)v^2$, the polynomial $\widetilde Q$ involves only the variables $X,Y_0,\ldots,Y_{(m+1)v^2}$ and has total degree at most $mv^2+1\leq(m+1)v^2$. Furthermore,
\[
    g(t)q(t)=\widetilde Q(U,f,\mathcal{D}f,\ldots,\mathcal{D}^{(m+1)v^2}f).
\]
Hence $g(t)q(t)\in H_{m+1}$, completing the proof.
\end{proof}

Let $h_m=\dim_{\F_p}H_m$. Note that $H_0=\F_p$ and hence $h_0=1$. We next establish an upper bound and a lower bound on $h_v$, and combine them to show that $\delta=o(1)$.

\paragraph{Upper bound on the dimension of $H_m$.}
By the relation between $\partial^i$ and $\mathcal{D}^i$ in Section~\ref{subsec:shifts-derivatives}, for every $i\in[b]$, we have $\partial^i f=\frac{1}{i!}\mathcal{D}^i f+\sum_{\ell=0}^{i-1}\alpha_{i,\ell}\mathcal{D}^\ell f$ for some $\alpha_{i,\ell}\in\F_p$. Since $p>b$, the linear transformation from $(f,\mathcal{D}f,\ldots,\mathcal{D}^b f)$ to $(f,\partial^1 f,\ldots,\partial^b f)$ is triangular with nonzero diagonal entries, and hence is invertible. Substituting the corresponding linear forms for $Y_0,\ldots,Y_b$ in the polynomial obtained in Lemma~\ref{lem:ratio-equation} therefore gives a nonzero polynomial of total degree at most $2b^2$ that vanishes at $(U,f,\mathcal{D}f,\ldots,\mathcal{D}^b f)$.

In \cite[Lemma~6.6]{HKS26}, higher derivatives of polynomial solutions to algebraic differential equations are expressed in terms of lower derivatives, with degree bounds growing linearly in the derivative order. We extend this result to rational functions and to both the additive and multiplicative cases.

\begin{lemma}\label{lem:higher-derivatives}
There exist an integer $u\in\{0,\ldots,b\}$ and a nonzero rational function $\Lambda(t)\in\F_p(t)$ such that, for every integer $i\geq 0$, $\mathcal{D}^i f$ can be expressed as a polynomial over $\F_p$ in the functions $U,f,\mathcal{D}f,\ldots,\mathcal{D}^u f,\Lambda^{-1},$ with total degree at most $2(2b^2+1)(i+1)$.
\end{lemma}

\begin{proof}
See Appendix~\ref{sec:root-distribution}.
\end{proof}

By Lemma~\ref{lem:higher-derivatives}, for every $0\leq i\leq mv^2$, the function $\mathcal{D}^i f$ can be expressed as a polynomial of total degree at most $2(2b^2+1)(mv^2+1)$ in the $u+3$ functions listed in the lemma. Since every element of $H_m$ is a polynomial of total degree at most $mv^2$ in $U,f,\mathcal{D}f,\ldots,\mathcal{D}^{mv^2}f$, substituting these expressions shows that $H_m$ is spanned by monomials of total degree at most $2(2b^2+1)mv^2(mv^2+1)$ in these $u+3$ functions. Counting such monomials gives
\[
    h_m\leq
    \binom{2(2b^2+1)mv^2(mv^2+1)+u+3}{u+3}.
\]
Since $m\leq v$ and $u\leq b$, we have $h_m\leq v^{O(b)}$ for sufficiently large $v$. Moreover, since $b$ and $v$ are independent of $n$ and $\abs{S}\geq\ceil{\log_2 n}$, we have $h_m\leq\abs{S}$ for sufficiently large $n$.

\paragraph{Lower bound on the dimension of $H_m$.}
To study the growth of $h_m$, we consider the truncated expansions $  \widetilde q(t,z)=\sum_{\ell=0}^{v^2-1} (\partial^\ell q)(t)z^\ell$ of functions $q(t)\in H_m$ and their multiples $g(t)\widetilde q(t,z)$.

Since $g$ vanishes on $E\cap Z$, the evaluation vectors of $g(t)\widetilde q(t,z)$ are zero in all coordinates indexed by $E\cap Z$. On $G\setminus Z$, multiplication by $g$ preserves linear independence, since it scales each coordinate by a nonzero scalar. Thus we can combine linearly independent evaluation vectors of $\widetilde q(t,z)$ on $E\cap Z$ with those of $g(t)\widetilde q(t,z)$ on $G\setminus Z$ to obtain a larger collection of linearly independent vectors on the union of the two sets. Using the shift set $S$ to bound the sizes of these collections, we obtain the following lemma.

\begin{lemma}\label{lem:dimension-growth}
For every $m\in\{0,\ldots,v-1\}$, we have $ h_{m+1}\geq\left(1+\delta-\frac{2md}{v^2n}\right)h_m.$
\end{lemma}

\begin{proof}
See Appendix~\ref{sec:root-distribution}.
\end{proof}

By Lemma~\ref{lem:dimension-growth}, for every $0\leq m<v$, we have $h_{m+1}\geq \left(1+\delta-\frac{2d}{vn}\right)h_m.$ Since $d\leq jrn$ and $v\geq 2jr+1$, the factor on the right-hand side is positive. Iterating this inequality and using $h_0=1$ together with the upper bound on $h_v$, we obtain $\left(1+\delta-\frac{2d}{vn}\right)^v\leq h_v\leq v^{O(b)}.$ Taking the $v$-th root and rearranging gives
\[
    \delta\leq v^{O(b)/v}-1+\frac{2jr}{v}
    =O_{b,j,r}\left(\frac{\log v}{v}\right).
\]
Recall that $\delta$ is independent of the choice of $v$. For every sufficiently large fixed $v$, the above inequality holds for all sufficiently large $n$. Thus, letting $n\to\infty$ with $v$ fixed, we obtain $\limsup_{n\to\infty}\delta\leq O_{b,j,r}\left(\frac{\log v}{v}\right).$ Since $v$ can be chosen arbitrarily large, letting $v\to\infty$ gives $\limsup_{n\to\infty}\delta\leq 0$. Together with $\delta>0$, this shows that $\delta=o(1)$.

\paragraph{Completing the proof.}
Since $\delta=o(1)$ and $\abs{E'}\leq 2n$, for every $j\in[r]$, we have $\abs{E\cap Z_j} \leq\frac{\abs{E'}}{\abs{G}}\abs{Z_j}+o(n).$ Recall that $f(t)$ and $\bc^\top\bv(t)$ have the same zeros with the same multiplicities in $G$. Since the numerator of $f(t)$ has degree at most $D$, we have $\sum_{j=1}^r\abs{Z_j}\leq D$. Consequently,
\[
    \sum_{i=1}^n\min\{r,\ord_{x_i}(\bc^\top\bv(t))\}=\sum_{j=1}^r\abs{E\cap Z_j}\leq\frac{\abs{E'}}{\abs{G}}\sum_{j=1}^r\abs{Z_j}+o(n)\leq\frac{\abs{E'}D}{\abs{G}}+o(n).
\]
This establishes \eqref{eq:root-distribution}, with an error term uniform over all $\bc\in\F_p^h$ satisfying $\bc^\top\bv(t)\neq 0$.

Applying the Rank Loss Lemma (Lemma~\ref{lem:rank-loss}), we obtain
\[
    \sum_{i=1}^n\rank(A_iV(x_i))
    \geq rw-\frac{a+1}{2}
    \left(\frac{\abs{E'}D}{\abs{G}}+o(n)\right).
\]
Since $a\leq L$ and $\abs{G}\geq p-1$, the field size condition in Theorem~\ref{thm:RS-list-decoding} implies that $(a+1)\abs{E'}/(2\abs{G})\leq 1+o(1)$. Together with $D=O(n)$, this establishes the desired lower bound \eqref{eq:degree-rank-lower-bound}.

Combining \eqref{eq:degree-rank-lower-bound} with \eqref{eq:degree-rank-upper-bound}, we obtain $ rw-o(n)\leq D+\sum_{i=1}^n\rank(A_iV(x_i)) \leq r(k+\eta n/2).$ For sufficiently large $n$, this contradicts our assumption that $w>k+\eta n$.

Therefore, $w\leq k+\eta n$. It follows that $A(\cL)\leq Lw\leq L(k+\eta n)$, which, by Lemma~\ref{lem:extra-agreements}, contradicts our choice of $\cL$. This completes the proof of the average-radius list decoding bound in Theorem~\ref{thm:RS-list-decoding}.

\subsection{Deterministic list decoding}

Brakensiek et al.~\cite{BCP26} established deterministic list decoding of Reed-Solomon codes over prime fields up to capacity. Jeronimo~\cite{Jeronimo26} extended this result to list recovery. For the algorithmic part of Theorem~\ref{thm:RS-list-decoding}, we use the following theorem.

\begin{thm}[{\cite[Theorem~1.1]{Jeronimo26}}]\label{thm:jeronimo-decoding}
Fix $0<\eps<1$ and a positive integer $\ell$. For sufficiently large $n$, let $p\geq n$ be a prime, let $x_1,\ldots,x_n$ be distinct elements of $\F_p$, and let $1\leq k\leq(1-\eps)n$. Given sets $\mathcal{S}_1,\ldots,\mathcal{S}_n\subseteq\F_p$ with $\abs{\mathcal{S}_i}\leq\ell$ for every $i\in[n]$, there is a deterministic algorithm that finds all polynomials $f\in\F_p[t]$ of degree less than $k$ satisfying
\[
    \abs{\{i\in[n]:f(x_i)\in\mathcal{S}_i\}}
    \geq k+\ceil{\eps n},
\]
using $p^{O_{\eps,\ell}(1)}$ field operations. Moreover, the number of such polynomials is at most $n^{O_{\eps,\ell}(1)}$.
\end{thm}

Since $p\geq n$ and $k\leq(1-\eps)n$, we can apply Theorem~\ref{thm:jeronimo-decoding} with $\ell=1$ and $\mathcal{S}_i=\{y_i\}$ for every $i\in[n]$, where $\by=(y_1,\ldots,y_n)\in\F_p^n$ is the received word. This gives a deterministic list decoding algorithm for $\cC$ up to radius $1-k/n-\eps$ using $p^{O_\eps(1)}$ field operations. By the average-radius list decoding bound proved above, the output list has size at most $L$. In particular, when $p=O(n)$, the algorithm runs in time polynomial in $n$.

This completes the proof of Theorem~\ref{thm:RS-list-decoding}.

\section{Proof of Lemma~\ref{lem:rank-loss}}
\label{sec:rank-loss}
In this section, we prove Lemma~\ref{lem:rank-loss}. We first express the total rank loss in terms of a polynomial matrix and then bound this loss using the assumed bound on the roots of linear combinations of the minors of $V(t)$. Recall that $A(\mathcal{F})=aw$ and $A(T)\leq(\abs{T}-1)w$ for every nonempty subset $T\subseteq\mathcal{F}$.

Define the polynomial matrix
\[
    W(t)=
    \begin{pmatrix}
        1 & \mathbf{0}\\
        \mathbf{1} & V(t)
    \end{pmatrix}
    \in\F_p[t]^{(a+1)\times(r+1)},
\]
whose rows correspond to $f_0,\ldots,f_a$ in this order. For any $T\subseteq\mathcal{F}$, let $W_T(t)$ denote the submatrix of $W(t)$ consisting of the rows corresponding to the polynomials in $T$.

For each $i\in[n]$ with $\mathcal{F}_i\neq\emptyset$, fix a polynomial $f_\ell\in\mathcal{F}_i$. Subtracting the row corresponding to $f_\ell$ from the row corresponding to each $f_j\in\mathcal{F}_i\setminus\{f_\ell\}$ gives $ (1,\be_jV(x_i))-(1,\be_\ell V(x_i)) =(0,(\be_j-\be_\ell)V(x_i)).$ By the definition of $A_i$, we have
\[
    \mathrm{Row}_{\F_p}(A_iV(x_i))
    =\spa_{\F_p}\{(\be_j-\be_\ell)V(x_i):
    f_j\in\mathcal{F}_i\setminus\{f_\ell\}\}.
\]
Since the fixed row has first entry one and all the resulting difference vectors have first entry zero, we obtain $\rank(W_{\mathcal{F}_i}(x_i)) =1+\rank(A_iV(x_i)).$ If $\mathcal{F}_i=\emptyset$, both ranks are zero. Therefore,
\[
    \begin{aligned}
        \sum_{i=1}^{n}
        \left(\abs{\mathcal{F}_i}-\rank(W_{\mathcal{F}_i}(x_i))\right)
        =A(\mathcal{F})-\sum_{i=1}^{n}\rank(A_iV(x_i))=aw-\sum_{i=1}^{n}\rank(A_iV(x_i)).
    \end{aligned}
\]
Thus, to prove Lemma~\ref{lem:rank-loss}, it suffices to show that
\begin{equation}\label{eq:row-rank-loss}
    \sum_{i=1}^{n}
    \left(\abs{\mathcal{F}_i}-\rank(W_{\mathcal{F}_i}(x_i))\right)
    \leq (a-r)w+\frac{a+1}{2}D_*.
\end{equation}

\paragraph{A lower triangular form.}

Subtracting the first row of $W(t)$ from all other rows shows that $\rank_{\F_p(t)}(W(t))=1+\rank_{\F_p(t)}(V(t))=r+1$. Choose any $r+1$ linearly independent rows of $W(t)$ and fix an ordering of these rows.

We make the square matrix formed by these rows lower triangular using invertible column operations over $\F_p[t]$. Since the first chosen row has first entry one, we can subtract suitable polynomial multiples of the first column from the other columns to transform this row into $(1,0,\ldots,0)$. For the second chosen row, we use the Euclidean algorithm on columns $2,\ldots,r+1$ to make its second entry the greatest common divisor of the entries in these columns and all its subsequent entries zero. These operations leave the first chosen row unchanged. Continuing in this way, we obtain a lower triangular matrix of the form
\[
    \begin{pmatrix}
        1 & 0 & \cdots & 0\\
        * & q_2(t) & \cdots & 0\\
        \vdots & \vdots & \ddots & \vdots\\
        * & * & \cdots & q_{r+1}(t)
    \end{pmatrix},
\]
where all diagonal entries are nonzero since the chosen rows are linearly independent. For convenience, set $q_1(t)=1$.

We apply these column operations to the entire matrix $W(t)$ and denote the resulting matrix by $P(t)$. For any $T\subseteq\mathcal{F}$, let $P_T(t)$ denote the submatrix consisting of the rows corresponding to the polynomials in $T$. Since the column operations are invertible over $\F_p[t]$, they remain invertible at every evaluation point $x_i$. Hence $\rank(P_T(x_i))=\rank(W_T(x_i))$ for every $T\subseteq\mathcal{F}$ and $i\in[n]$.

As noted in Section~\ref{subsec:polynomial-matrices}, a polynomial matrix invertible over $\F_p[t]$ has a nonzero constant determinant. Thus the column operations multiply every minor of order $r+1$ of $W(t)$ by a nonzero constant. Before these operations, expanding any such minor along the first column using Theorem~\ref{thm:laplace-expansion} gives a linear combination over $\F_p$ of the minors of order $r$ of $V(t)$. Therefore, the determinant $\prod_{j=2}^{r+1}q_j(t)$ of the lower triangular matrix is a nonzero linear combination over $\F_p$ of the minors of order $r$ of $V(t)$.

At any evaluation point $x_i$, each vanishing diagonal entry contributes at least one to the root multiplicity of $\prod_{j=2}^{r+1}q_j(t)$. Since $q_1(t)=1$, at most $r$ diagonal entries can vanish at $x_i$. By the assumption of Lemma~\ref{lem:rank-loss}, we obtain
\begin{equation}\label{eq:diagonal-roots}
    \begin{aligned}
        \sum_{j=2}^{r+1}\abs{\{i\in[n]:q_j(x_i)=0\}}
        \leq\sum_{i=1}^{n}
        \min\left\{r,\ord_{x_i}\left(\prod_{j=2}^{r+1}q_j(t)\right)\right\}\leq D_*.
    \end{aligned}
\end{equation}
In particular, at most one diagonal entry has more than $D_*/2$ zeros in $E$.

We consider all choices of $r+1$ linearly independent rows of $W(t)$, orderings of these rows, and invertible column operations over $\F_p[t]$ for which the chosen rows form a lower triangular matrix with $q_1(t)=1$. We distinguish two cases according to whether some such lower triangular matrix has a diagonal entry with more than $D_*/2$ zeros in $E$.

For any such choice, let $P(t)$ be the matrix obtained by applying the column operations to $W(t)$, and let $f_{\ell_1},\ldots,f_{\ell_{r+1}}$ be the polynomials corresponding to the chosen rows in this order. For each $f\in\mathcal{F}$ and $j\in[r+1]$, let $P_{f,j}(t)$ denote the entry in column $j$ of the row corresponding to $f$. Define
\[
    \mathcal{M}_j:=\left\{f\in\mathcal{F}:P_{f,j}(t)\neq 0,\ 
    P_{f,\ell}(t)=0\text{ for all }j<\ell\leq r+1\right\},
    \qquad j\in[r+1].
\]
The sets $\mathcal{M}_1,\ldots,\mathcal{M}_{r+1}$ form a partition of $\mathcal{F}$, and each $\mathcal{M}_j$ is nonempty since $f_{\ell_j}\in\mathcal{M}_j$. For each $i\in[n]$ and $j\in[r+1]$, define
\[
    b_{i,j}:=\dim_{\F_p}\spa_{\F_p}
    \{P_{f,j}(x_i):f\in(\mathcal{M}_j)_i\}.
\]
Note that $b_{i,j}=1$ if and only if $P_{f,j}(x_i)\neq 0$ for some $f\in(\mathcal{M}_j)_i$, and $b_{i,j}=0$ otherwise.

\begin{lemma}\label{lem:single-column-blocks}
Suppose that in every lower triangular form described above, each diagonal entry has at most $D_*/2$ zeros in $E$. Then \eqref{eq:row-rank-loss} holds.
\end{lemma}

\begin{proof}
Fix any such lower triangular form. We first show that for every $j\in[r+1]$ and $f\in\mathcal{M}_j$, $\abs{\{i\in[n]:P_{f,j}(x_i)=0\}}\leq D_*/2.$ If $j=1$, the row corresponding to $f$ is $(P_{f,1}(t),0,\ldots,0)$. Since every row of $W(t)$ has first entry one and the column operations are invertible at every evaluation point, every row of $P(x_i)$ is nonzero. Hence $P_{f,1}(x_i)\neq 0$ for every $i\in[n]$.

If $j\geq 2$, consider the rows corresponding to $f_{\ell_1},\ldots,f_{\ell_{j-1}},f, f_{\ell_{j+1}},\ldots,f_{\ell_{r+1}}$ in this order. By the definition of $\mathcal{M}_j$, these rows form a lower triangular matrix with nonzero diagonal entries $q_1(t),\ldots,q_{j-1}(t),P_{f,j}(t), q_{j+1}(t),\ldots,q_{r+1}(t).$ By the assumption of the lemma, $P_{f,j}(t)$ has at most $D_*/2$ zeros in $E$.

Since $b_{i,j}\in\{0,1\}$, we have
\[
    \begin{aligned}
        \sum_{i=1}^{n}(\abs{(\mathcal{M}_j)_i}-b_{i,j})
        &=A(\mathcal{M}_j)+
        \abs{\{i\in[n]:(\mathcal{M}_j)_i\neq\emptyset,\ b_{i,j}=0\}}\\
        &\leq A(\mathcal{M}_j)+
        \sum_{f\in\mathcal{M}_j}\abs{\{i\in[n]:P_{f,j}(x_i)=0\}}.
    \end{aligned}
\]
Therefore, whenever $P_{f,j}(t)$ has at most $D_*/2$ zeros in $E$ for every $f\in\mathcal{M}_j$, we obtain
\begin{equation}\label{eq:single-column-loss}
    \sum_{i=1}^{n}(\abs{(\mathcal{M}_j)_i}-b_{i,j})
    \leq(\abs{\mathcal{M}_j}-1)w+\frac{\abs{\mathcal{M}_j}}{2}D_*.
\end{equation}

For each $i\in[n]$ and each $j$ with $b_{i,j}=1$, choose a row corresponding to some $f\in(\mathcal{M}_j)_i$ with $P_{f,j}(x_i)\neq 0$. Ordering the chosen rows by their last nonzero columns and restricting them to these columns gives a lower triangular matrix with nonzero diagonal entries. Hence $ \rank(W_{\mathcal{F}_i}(x_i))  =\rank(P_{\mathcal{F}_i}(x_i)) \geq\sum_{j=1}^{r+1}b_{i,j}.$ Using \eqref{eq:single-column-loss} and $\sum_{j=1}^{r+1}\abs{\mathcal{M}_j}=a+1$, we obtain
\[
    \begin{aligned}
        \sum_{i=1}^{n}\left(\abs{\mathcal{F}_i}
        -\rank(W_{\mathcal{F}_i}(x_i))\right)
        &\leq\sum_{j=1}^{r+1}\sum_{i=1}^{n}
        (\abs{(\mathcal{M}_j)_i}-b_{i,j})\\
        &\leq\sum_{j=1}^{r+1}
        \left((\abs{\mathcal{M}_j}-1)w+
        \frac{\abs{\mathcal{M}_j}}{2}D_*\right)\\
        &=(a-r)w+\frac{a+1}{2}D_*.
    \end{aligned}
\]
This proves \eqref{eq:row-rank-loss}.
\end{proof}

\begin{lemma}\label{lem:two-column-block}
Suppose that some lower triangular form described above has a diagonal entry with more than $D_*/2$ zeros in $E$. Then \eqref{eq:row-rank-loss} holds.
\end{lemma}

\begin{proof}
Let $s$ be the smallest index for which some such lower triangular form satisfies $\abs{\{i\in[n]:q_s(x_i)=0\}}>D_*/2$. Since $q_1(t)=1$, we have $s\geq 2$. Fix such a choice of the ordered rows and the column operations.

We merge columns $s-1$ and $s$ and keep all other columns separate. Write $\mathcal{M}=\mathcal{M}_{s-1}\cup\mathcal{M}_s$ and define $\mathbf{p}_f(t):=(P_{f,s-1}(t),P_{f,s}(t))$ for $f\in\mathcal{M}.$ By the definition of $\mathcal{M}$, we have $\mathbf{p}_f(t)\neq\mathbf{0}$ and $P_{f,j}(t)=0$ for all $j>s$.

For every $j\in[r+1]\setminus\{s-1,s\}$ and $f\in\mathcal{M}_j$, the polynomial $P_{f,j}(t)$ has at most $D_*/2$ zeros in $E$. Indeed, the case $j=1$ follows as in the proof of Lemma~\ref{lem:single-column-blocks}. For $j\geq 2$, replacing the $j$-th chosen row by the row corresponding to $f$ gives a lower triangular matrix whose $j$-th diagonal entry is $P_{f,j}(t)$ and whose $s$-th diagonal entry remains $q_s(t)$. Since $q_s(t)$ has more than $D_*/2$ zeros in $E$, the desired bound follows from \eqref{eq:diagonal-roots}. Consequently, \eqref{eq:single-column-loss} holds for every $j\in[r+1]\setminus\{s-1,s\}$.

We next show that for every $f\in\mathcal{M}$, $ \abs{\{i\in[n]:\mathbf{p}_f(x_i)=\mathbf{0}\}} \leq D_*/2.$ If $s=2$, the row corresponding to $f$ is $(\mathbf{p}_f(t),0,\ldots,0)$. Since every row of $P(x_i)$ is nonzero, we have $\mathbf{p}_f(x_i)\neq\mathbf{0}$ for every $i\in[n]$.

Suppose that $s>2$. The vectors
\[
    \mathbf{p}_{f_{\ell_{s-1}}}(t)=(q_{s-1}(t),0),
    \qquad
    \mathbf{p}_{f_{\ell_s}}(t)=(P_{f_{\ell_s},s-1}(t),q_s(t))
\]
are linearly independent over $\F_p(t)$. Hence, for any $f\in\mathcal{M}$, we can choose $f'\in\{f_{\ell_{s-1}},f_{\ell_s}\}$ such that $\mathbf{p}_f(t)$ and $\mathbf{p}_{f'}(t)$ are linearly independent.

Replace the $(s-1)$-st and $s$-th chosen rows by the rows corresponding to $f$ and $f'$, respectively. Using the Euclidean algorithm, we perform invertible column operations on columns $s-1$ and $s$ to transform $\mathbf{p}_f(t)$ into $(\gcd(P_{f,s-1}(t),P_{f,s}(t)),0).$ The resulting square matrix is lower triangular with nonzero diagonal entries, and all diagonal entries outside positions $s-1$ and $s$ remain unchanged. By the minimality of $s$, the new $(s-1)$-st diagonal entry has at most $D_*/2$ zeros in $E$. Since
\[
    \gcd(P_{f,s-1}(t),P_{f,s}(t))(x_i)=0
    \quad\Longleftrightarrow\quad
    \mathbf{p}_f(x_i)=\mathbf{0},
\]
this proves the desired bound on the common zeros. We return to the original matrix $P(t)$ for the remaining proof.

For each $i\in[n]$, define $b_i:=\dim_{\F_p}\spa_{\F_p} \{\mathbf{p}_f(x_i):f\in\mathcal{M}_i\}.$ We aim to prove that
\begin{equation}\label{eq:merged-column-loss}
    \sum_{i=1}^{n}(\abs{\mathcal{M}_i}-b_i)
    \leq(\abs{\mathcal{M}}-2)w+\frac{\abs{\mathcal{M}}}{2}D_*.
\end{equation}

Partition $\mathcal{M}$ into nonempty subsets $T_1,\ldots,T_m$ such that $f,g\in\mathcal{M}$ belong to the same subset if and only if $\spa_{\F_p(t)}\{\mathbf{p}_f(t)\} =\spa_{\F_p(t)}\{\mathbf{p}_g(t)\}.$ Since $\mathbf{p}_{f_{\ell_{s-1}}}(t)$ and $\mathbf{p}_{f_{\ell_s}}(t)$ are linearly independent, we have $m\geq 2$. For each $i\in[n]$, define
\[
    t_i:=\abs{\{j\in[m]:(T_j)_i\neq\emptyset\}},
    \qquad
    \rho_i:=\frac{(m-2)\min\{1,t_i\}+t_i}{m-1}.
\]
Since $0\leq t_i\leq m$, we have $\rho_i\leq\min\{2,t_i\}$. Moreover,
\[
    \abs{\mathcal{M}_i}-\rho_i
    =\frac{(m-2)(\abs{\mathcal{M}_i}-1)_+
    +\sum_{j=1}^{m}(\abs{(T_j)_i}-1)_+}{m-1}.
\]
Summing over $i\in[n]$ and using the bounds on $A(\mathcal{M})$ and $A(T_j)$, we obtain
\[
    \begin{aligned}
        \sum_{i=1}^{n}(\abs{\mathcal{M}_i}-\rho_i)
        &=\frac{(m-2)A(\mathcal{M})+\sum_{j=1}^{m}A(T_j)}{m-1}\\
        &\leq\frac{(m-2)(\abs{\mathcal{M}}-1)+\abs{\mathcal{M}}-m}{m-1}w=(\abs{\mathcal{M}}-2)w.
    \end{aligned}
\]

We next bound $\sum_{i=1}^{n}(\rho_i-b_i)$. Fix a representative $g_j\in T_j$ for each $j\in[m]$. For every $1\leq j<\ell\leq m$, define
\[
    F_{j\ell}(t):=
    \det\begin{pmatrix}
        \mathbf{p}_{g_j}(t)\\
        \mathbf{p}_{g_\ell}(t)
    \end{pmatrix}
    \prod_{\nu\in[r+1]\setminus\{s-1,s\}}q_\nu(t).
\]
This is the determinant of the square matrix obtained by replacing the $(s-1)$-st and $s$-th chosen rows of $P(t)$ by the rows corresponding to $g_j$ and $g_\ell$, respectively. Since $g_j$ and $g_\ell$ belong to different subsets, their corresponding vectors are linearly independent over $\F_p(t)$. Thus $F_{j\ell}(t)$ is a nonzero linear combination over $\F_p$ of the minors of order $r$ of $V(t)$. By the assumption of Lemma~\ref{lem:rank-loss}, we have $\sum_{i=1}^{n}\min\{r,\ord_{x_i}F_{j\ell}(t)\} \leq D_*.$

For each $i\in[n]$, define
\[
    \begin{aligned}
        \lambda_i:=\;&\abs{\{f\in\mathcal{M}\setminus\{g_1,\ldots,g_m\}:
        \mathbf{p}_f(x_i)=\mathbf{0}\}}+\frac{1}{m-1}\sum_{1\leq j<\ell\leq m}
        \min\{r,\ord_{x_i}F_{j\ell}(t)\}.
    \end{aligned}
\]
Using the bounds on the common zeros of $\mathbf{p}_f(t)$ and the root multiplicities of $F_{j\ell}(t)$, we obtain
\[
    \sum_{i=1}^{n}\lambda_i
    \leq\frac{\abs{\mathcal{M}}-m}{2}D_*+
    \frac{\binom{m}{2}}{m-1}D_*
    =\frac{\abs{\mathcal{M}}}{2}D_*.
\]

We claim that $\rho_i-b_i\leq\lambda_i$ for every $i\in[n]$. First, observe that
\[
    \min\{r,\ord_{x_i}F_{j\ell}(t)\}
    \geq\abs{\{g\in\{g_j,g_\ell\}:\mathbf{p}_g(x_i)=\mathbf{0}\}}.
\]
Indeed, each of the two vectors $\mathbf{p}_{g_j}(t)$ and $\mathbf{p}_{g_\ell}(t)$ that vanishes at $x_i$ contributes a factor of $t-x_i$ to the determinant defining $F_{j\ell}(t)$. At most two such factors are counted, and when $r=1$, no vector $\mathbf{p}_f(x_i)$ can vanish since $s=2$. As each representative occurs in exactly $m-1$ pairs, we obtain $\lambda_i\geq\abs{\{f\in\mathcal{M}:\mathbf{p}_f(x_i)=\mathbf{0}\}}.$

If $b_i=2$, then $\rho_i\leq b_i$. If $b_i=0$, then $\mathbf{p}_f(x_i)=\mathbf{0}$ for every $f\in\mathcal{M}_i$, so $\rho_i\leq\abs{\mathcal{M}_i}\leq\lambda_i$. Thus the claim holds in both cases.

Suppose that $b_i=1$. If $\mathbf{p}_f(x_i)=\mathbf{0}$ for some $f\in\mathcal{M}$, then $\rho_i-b_i\leq 1\leq\lambda_i$. Otherwise, all these vectors are nonzero. For each $j$ with $(T_j)_i\neq\emptyset$ and every $f\in(T_j)_i$, we have
\[
    \det\begin{pmatrix}
        \mathbf{p}_{g_j}(t)\\
        \mathbf{p}_f(t)
    \end{pmatrix}=0.
\]
Since $b_i=1$, all $t_i$ representative vectors $\mathbf{p}_{g_j}(x_i)$ with $(T_j)_i\neq\emptyset$ span the same one-dimensional space. Hence $F_{j\ell}(x_i)=0$ for every pair of these $t_i$ subsets, giving $\lambda_i\geq\frac{\binom{t_i}{2}}{m-1} \geq\frac{t_i-1}{m-1}=\rho_i-b_i.$ This proves the claim.

Combining the bounds on $\sum_{i=1}^{n}(\abs{\mathcal{M}_i}-\rho_i)$ and $\sum_{i=1}^{n}\lambda_i$, we obtain
\[
    \begin{aligned}
        \sum_{i=1}^{n}(\abs{\mathcal{M}_i}-b_i)
        &=\sum_{i=1}^{n}(\abs{\mathcal{M}_i}-\rho_i)
        +\sum_{i=1}^{n}(\rho_i-b_i)\\
        &\leq(\abs{\mathcal{M}}-2)w+\sum_{i=1}^{n}\lambda_i\leq(\abs{\mathcal{M}}-2)w+\frac{\abs{\mathcal{M}}}{2}D_*.
    \end{aligned}
\]
This proves \eqref{eq:merged-column-loss}.

For each $i\in[n]$, choose $b_i$ rows corresponding to polynomials in $\mathcal{M}_i$ and $b_i$ columns from columns $s-1,s$ that form an invertible square matrix $Q$. For every separate column $j$ with $b_{i,j}=1$, choose a row corresponding to some $f\in(\mathcal{M}_j)_i$ with $P_{f,j}(x_i)\neq 0$, together with column $j$. Ordering the chosen rows and columns according to their respective column groups gives a block lower triangular submatrix of $P_{\mathcal{F}_i}(x_i)$ of the form
\[
    \begin{pmatrix}
        L_1 & 0 & 0\\
        * & Q & 0\\
        * & * & L_2
    \end{pmatrix},
\]
where $L_1$ and $L_2$ are lower triangular matrices with nonzero diagonal entries corresponding to the separate columns before and after the merged columns, respectively. Empty blocks are omitted. Since this submatrix is invertible, we have
\[
    \rank(W_{\mathcal{F}_i}(x_i))
    =\rank(P_{\mathcal{F}_i}(x_i))
    \geq b_i+\sum_{j\in[r+1]\setminus\{s-1,s\}}b_{i,j}.
\]
Using \eqref{eq:single-column-loss} and \eqref{eq:merged-column-loss}, we obtain
\[
    \begin{aligned}
        \sum_{i=1}^{n}\left(\abs{\mathcal{F}_i}
        -\rank(W_{\mathcal{F}_i}(x_i))\right)&\leq
        \sum_{j\in[r+1]\setminus\{s-1,s\}}
        \left((\abs{\mathcal{M}_j}-1)w+
        \frac{\abs{\mathcal{M}_j}}{2}D_*\right)\\
        &\qquad +(\abs{\mathcal{M}}-2)w+\frac{\abs{\mathcal{M}}}{2}D_*\\
        &=(a-r)w+\frac{a+1}{2}D_*.
    \end{aligned}
\]
This proves \eqref{eq:row-rank-loss}.
\end{proof}

In both cases, we obtain the same upper bound on the total rank loss. Combining Lemmas~\ref{lem:single-column-blocks} and~\ref{lem:two-column-block}, we conclude that $\sum_{i=1}^{n}\rank(A_iV(x_i)) \geq rw-\frac{a+1}{2}D_*.$ This completes the proof of Lemma~\ref{lem:rank-loss}.

\bibliographystyle{alpha}
\bibliography{refs}

\appendix
\numberwithin{equation}{section}

\section{Interpolation for Polynomial Vectors}\label{sec:vector-interpolation}
In this appendix, we prove Theorem~\ref{thm:vector-interpolation} by extending the interpolation method of Brakensiek et al.~\cite[Section~3]{BCP26} to polynomial vectors. We first construct an interpolation polynomial $Q$ and then use the shifts in $S$ to obtain the desired polynomial $P_0$.

Recall that $\mathbf{u}_2(t),\ldots,\mathbf{u}_h(t)$ form a basis of $\ker(\bv(t)^\top)$ over $\F_p(t)$ and satisfy $\deg(\mathbf{u}_j(t))_s\leq K_s$ and $(t-x_i)^{\mu_{i,s}}\mid(C_i\mathbf{u}_j(t))_s$ for every $j\in\{2,\ldots,h\}$, $s\in[h]$, and $i\in[n]$. Moreover, by Lemma~\ref{lem:degree-margin}, we have $\sum_{i=1}^{n}\sum_{s=1}^{h}\mu_{i,s} -\sum_{s=1}^{h}K_s>\frac{\eta n}{2a}.$

Fix a sufficiently large integer $b\geq\max\{a,h\}$ depending only on $a$ and $\eta$. We consider polynomial vectors of the form $\mathbf{q}(t)=\sum_{j=2}^{h}c_j(t)\mathbf{u}_j(t)$ where $\deg c_j\leq b$ and the coefficients of $c_2(t),\ldots,c_h(t)$ may lie in any extension field of $\F_p$. Every such vector satisfies $\deg(\mathbf{q}(t))_s\leq K_s+b$ and $(t-x_i)^{\mu_{i,s}}\mid(C_i\mathbf{q}(t))_s$ for every $s\in[h]$ and $i\in[n]$.

We use the shifts $\sigma_u$ and the operators $\partial^j$ defined in Section~\ref{subsec:shifts-derivatives}. For every $u\in S$, let $\mathbf{q}_u(t)=\mathbf{q}(\sigma_u^{-1}(t))$. We have $ \deg(\mathbf{q}_u(t))_s\leq K_s+b$ and $(t-\sigma_u(x_i))^{\mu_{i,s}}\mid(C_i\mathbf{q}_u(t))_s.$

Our goal is to interpolate a nonzero polynomial $Q\in\F_p[X,\bY_0,\ldots,\bY_b]$ satisfying the following two properties:
\begin{itemize}
    \item The polynomial $Q$ satisfies the degree bounds
    \begin{equation}\label{eq:vector-Q-degrees}
        \deg_X Q<\frac{\eta nb}{4a},
        \qquad
        \deg_{Y_{0,s},\ldots,Y_{b,s}}Q<b
        \quad\text{for every }s\in[h].
    \end{equation}
    \item For every polynomial vector $\mathbf{q}(t)$ of the above form and every $u\in S$, we have
    \begin{equation}\label{eq:shifted-vector-relation}
        Q(t,\mathbf{q}_u(t),\partial^1\mathbf{q}_u(t),\ldots,
        \partial^b\mathbf{q}_u(t))=0.
    \end{equation}
\end{itemize}

\subsection{Local interpolation constraints}

For each $i\in[n]$ and $u\in S$, write $x=\sigma_u(x_i)$, $C=C_i$, and $\boldsymbol{\mu}=(\mu_1,\ldots,\mu_h)$, where $\mu_s=\mu_{i,s}$ for $s\in[h]$. We require $Q$ to satisfy a series of local constraints at each such tuple $(x,C,\boldsymbol{\mu})$. The purpose of these constraints is to ensure that if a polynomial vector satisfies $(t-x)^{\mu_s}\mid(C\mathbf{q}_u(t))_s$ for every $s\in[h]$, then the specialization $Q(t,\mathbf{q}_u(t),\partial^1\mathbf{q}_u(t),\ldots, \partial^b\mathbf{q}_u(t))$ has a zero of multiplicity at least $b\sum_{s=1}^{h}\mu_s$ at $t=x$.

To encode these vanishing conditions, introduce independent variables $Z_{\ell,s}$ for $0\leq\ell\leq b$ and $s\in[h]$, and let $\mathbf{Z}_\ell=(Z_{\ell,1},\ldots,Z_{\ell,h})^\top$. Make the substitution
\[
    \begin{aligned}
        X=x+T,\qquad
        \bY_j&=C^{-1}
        \left(
        [z^j]\left((\tau_z(x+T)-x)^{\mu_s}
        \sum_{\ell=0}^{b}Z_{\ell,s}z^\ell\right)
        \right)_{s=1}^{h},
        \qquad 0\leq j\leq b,
    \end{aligned}
\]
where the vector on the right is a column vector. Note that
\[
    \tau_z(x+T)-x=
    \begin{cases}
        T+z, & \text{in the additive case},\\
        T+(x+T)z, & \text{in the multiplicative case}.
    \end{cases}
\]

Let $Q^{(x,C,\boldsymbol{\mu})}(T,\mathbf{Z}_0,\ldots,\mathbf{Z}_b)$ be the polynomial obtained from $Q$ under this substitution. We impose the following local constraint for every tuple $(x,C,\boldsymbol{\mu})$:
\begin{equation}\label{eq:vector-local-constraints}
    Q^{(x,C,\boldsymbol{\mu})}(T,\mathbf{Z}_0,\ldots,\mathbf{Z}_b)
    \equiv 0\pmod{T^{b\sum_{s=1}^{h}\mu_s}}.
\end{equation}
Note that these are homogeneous linear constraints on the coefficients of $Q$.

\begin{lemma}\label{lem:local-vector-interpolation}
Suppose that $(t-x)^{\mu_s}\mid(C\mathbf{q}_u(t))_s$ for every $s\in[h]$, and suppose that $Q$ satisfies \eqref{eq:vector-local-constraints} at $(x,C,\boldsymbol{\mu})$. Then
\[
    Q(x+T,\mathbf{q}_u(x+T),\ldots,
    (\partial^b\mathbf{q}_u)(x+T))
    \equiv 0\pmod{T^{b\sum_{s=1}^{h}\mu_s}}.
\]
\end{lemma}

\begin{proof}
By assumption, we can write $(C\mathbf{q}_u(t))_s=(t-x)^{\mu_s}g_s(t)$ where $s\in[h]$, for some polynomials $g_1(t),\ldots,g_h(t)$. Substituting $t=\tau_z(x+T)$ gives
\[
    \mathbf{q}_u(\tau_z(x+T))
    =C^{-1}
    \left(
        (\tau_z(x+T)-x)^{\mu_s}g_s(\tau_z(x+T))
    \right)_{s=1}^{h}.
\]
By the definition of $\partial^\ell$, we have
\[
    g_s(\tau_z(x+T))
    \equiv\sum_{\ell=0}^{b}
    (\partial^\ell g_s)(x+T)z^\ell
    \pmod{z^{b+1}}.
\]
Now substitute $Z_{\ell,s}=(\partial^\ell g_s)(x+T)$ for every $0\leq\ell\leq b$ and $s\in[h]$. Under this substitution, each vector $\bY_j$ in the definition of $Q^{(x,C,\boldsymbol{\mu})}$ becomes $(\partial^j\mathbf{q}_u)(x+T)$. The desired congruence then follows directly from \eqref{eq:vector-local-constraints}.
\end{proof}

Suppose that $Q$ satisfies the degree bounds in \eqref{eq:vector-Q-degrees} and the local constraints in \eqref{eq:vector-local-constraints}. Fix a polynomial vector $\mathbf{q}(t)$ of the above form and an element $u\in S$. By Lemma~\ref{lem:local-vector-interpolation}, the polynomial $Q(t,\mathbf{q}_u(t),\ldots,\partial^b\mathbf{q}_u(t))$ has a zero of multiplicity at least $b\sum_{s=1}^{h}\mu_{i,s}$ at $t=\sigma_u(x_i)$ for every $i\in[n]$.

On the other hand, since $\deg(\partial^j\mathbf{q}_u(t))_s\leq K_s+b$ for every $0\leq j\leq b$ and $s\in[h]$, we have
\[
    \begin{aligned}
        \deg_t Q(t,\mathbf{q}_u(t),\ldots,\partial^b\mathbf{q}_u(t))
        &<\frac{\eta nb}{4a}+b\sum_{s=1}^{h}(K_s+b)\\
        &=b\left(\sum_{s=1}^{h}K_s+\frac{\eta n}{4a}+hb\right)\\
        &<b\sum_{i=1}^{n}\sum_{s=1}^{h}\mu_{i,s},
    \end{aligned}
\]
where the last inequality follows from Lemma~\ref{lem:degree-margin} for sufficiently large $n$. Since $\sigma_u$ is injective, the shifted evaluation points are distinct, and we obtain $Q(t,\mathbf{q}_u(t),\partial^1\mathbf{q}_u(t),\ldots,\partial^b\mathbf{q}_u(t))=0$.

It remains to show that there exists a nonzero polynomial $Q$ satisfying both \eqref{eq:vector-Q-degrees} and \eqref{eq:vector-local-constraints}.

\subsection{Existence of an interpolation polynomial}

Let $\mathcal{Q}\subseteq\F_p[X,\bY_0,\ldots,\bY_b]$ be the span of the monomials
\[
    X^d\prod_{s=1}^{h}\prod_{j=0}^{b}Y_{j,s}^{e_{j,s}},
    \qquad
    d<\frac{\eta nb}{4a},\qquad
    \sum_{j=0}^{b}e_{j,s}<b\quad\text{for every }s\in[h],
\]
where all exponents are nonnegative integers. Thus $\mathcal{Q}$ is precisely the space of polynomials satisfying \eqref{eq:vector-Q-degrees}.

It remains to show that the homogeneous linear constraints in \eqref{eq:vector-local-constraints} admit a nonzero solution in $\mathcal{Q}$. To this end, we assign weights to the unknowns and equations of the linear system and show that the total weight of the unknowns is greater than that of the equations.

\paragraph{Assigning weights.}
Choose $\lambda\in(0,1)$ satisfying $2\lambda^b=1-\lambda$. Assign weight $\lambda^{j+1}$ to $Y_{j,s}$ and weight one to $X$. For each tuple $(x,C,\boldsymbol{\mu})$, assign weight $\lambda^{\ell+\mu_s+1}$ to $Z_{\ell,s}$ and weight $\lambda^{-1}$ to both $T$ and $z$. The weight of a monomial is the product of the weights of its variables, counted with multiplicity.

We assign to each unknown coefficient of $Q$ the weight of its corresponding monomial in $\mathcal{Q}$. Likewise, each equation in \eqref{eq:vector-local-constraints} is assigned the weight of the monomial whose coefficient is required to vanish.

We first observe that the substitution defining $Q^{(x,C,\boldsymbol{\mu})}$ does not decrease the weight of any monomial. Indeed, every monomial in $\tau_z(x+T)-x$ has weight at least $\lambda^{-1}$, and every term $Z_{\ell,s}z^\ell$ has weight $\lambda^{\mu_s+1}$. Hence every monomial in $(\tau_z(x+T)-x)^{\mu_s} \sum_{\ell=0}^{b}Z_{\ell,s}z^\ell$ has weight at least $\lambda^{-\mu_s}\lambda^{\mu_s+1}=\lambda$. Extracting the coefficient of $z^j$ multiplies the weight of each remaining monomial by $\lambda^j$. Thus every monomial in
\[
    [z^j]\left((\tau_z(x+T)-x)^{\mu_s}
    \sum_{\ell=0}^{b}Z_{\ell,s}z^\ell\right)
\]
has weight at least $\lambda^{j+1}$. Since $C^{-1}$ is a constant matrix, every monomial substituted for $Y_{j,s}$ has weight at least $\lambda^{j+1}$. Moreover, every term in $X=x+T$ has weight at least one. Therefore, an unknown can appear with a nonzero coefficient only in equations of at least its weight.

Suppose that the linear system has only the zero solution. Then its coefficient matrix has full column rank and contains an invertible square submatrix using all columns. A nonzero term in the determinant of this submatrix matches each column to a distinct row with a nonzero entry. Thus every unknown is matched to a distinct equation of at least its weight. Consequently, the total weight of the equations is at least the total weight of the unknowns.

To obtain a nonzero solution, it therefore suffices to show that the total weight of the unknowns is strictly greater than the total weight of the equations.

\paragraph{Total weight of the unknowns.}
For each $s\in[h]$, let $W$ denote the total weight of all monomials in $Y_{0,s},\ldots,Y_{b,s}$. We have
\[
    W=\sum_{e_0,\ldots,e_b\geq 0}
    \lambda^{\sum_{j=0}^{b}(j+1)e_j}
    =\prod_{j=1}^{b+1}\frac{1}{1-\lambda^j}.
\]
We claim that the total weight of all monomials of degree exactly $m$ in these variables is at most $\lambda^mW$. To see this, consider the map
\[
    \prod_{j=0}^{b}Y_{j,s}^{e_j}
    \longmapsto
    \prod_{j=1}^{b}Y_{j-1,s}^{e_j},
    \qquad \sum_{j=0}^{b}e_j=m.
\]
This map is injective, since $e_0=m-\sum_{j=1}^{b}e_j$. Moreover, the weight of each monomial is exactly $\lambda^m$ times that of its image. This proves the claim.

Consequently, the total weight of all monomials of degree at least $b$ is at most $\sum_{m=b}^{\infty}\lambda^mW =\frac{\lambda^b}{1-\lambda}W =\frac{W}{2}.$ Hence the total weight of all monomials of degree less than $b$ in $Y_{0,s},\ldots,Y_{b,s}$ is at least $W/2$. Since the degree restriction is imposed separately for each $s\in[h]$, and there are at least $\eta nb/(4a)$ choices for the exponent of $X$, the total weight of the unknowns is at least $\frac{\eta nb}{4a}\left(\frac{W}{2}\right)^h=\frac{\eta nbW^h}{2^{h+2}a}.$

\paragraph{Total weight of the equations.}
We first bound the total weight of the equations imposed at a fixed tuple $(x,C,\boldsymbol{\mu})$. Write $c=\sum_{s=1}^{h}\mu_s$. Since $0\leq\mu_s\leq a$ for every $s\in[h]$, we have $c\leq ha$.

The constraint in \eqref{eq:vector-local-constraints} requires the coefficients of all monomials of $T$-degree less than $bc$ to vanish. Allowing arbitrary monomials in the variables $Z_{\ell,s}$, we obtain the following upper bound on the total weight of these equations: $\left(\sum_{\rho=0}^{bc-1}\lambda^{-\rho}\right) \prod_{s=1}^{h}\prod_{\ell=0}^{b} \frac{1}{1-\lambda^{\ell+\mu_s+1}}.$ By the definition of $W$,
\[
        \prod_{s=1}^{h}\prod_{\ell=0}^{b}
        \frac{1}{1-\lambda^{\ell+\mu_s+1}}=W^h\prod_{s=1}^{h}\prod_{j=1}^{b+1}
        \frac{1-\lambda^j}{1-\lambda^{j+\mu_s}}=W^h\prod_{s=1}^{h}\prod_{j=1}^{\mu_s}
        \frac{1-\lambda^j}{1-\lambda^{b+1+j}}.
\]
For every $1\leq j\leq\mu_s$, using $j\leq a$ and $\lambda^b<1/2$, we have $\frac{1-\lambda^j}{1-\lambda^{b+1+j}}\leq\frac{j(1-\lambda)}{1-\lambda^b} \leq 2a(1-\lambda).$ Moreover, $\sum_{\rho=0}^{bc-1}\lambda^{-\rho}\leq\frac{\lambda^{-bc}}{1-\lambda}.$ It follows that the total weight of the equations imposed at $(x,C,\boldsymbol{\mu})$ is at most
\[
        \frac{W^h\lambda^{-bc}}{1-\lambda}
        \bigl(2a(1-\lambda)\bigr)^c
        =\frac{W^h}{1-\lambda}
        \left(\frac{2a(1-\lambda)}{\lambda^b}\right)^c=\frac{W^h(4a)^c}{1-\lambda}
        \leq\frac{W^h(4a)^{ha}}{1-\lambda}.
\]
Here the second equality follows from $2\lambda^b=1-\lambda$.

Recall that there are at most $2^{a+1}$ distinct tuples $(C_i,\mu_{i,1},\ldots,\mu_{i,h})$. Since $x\in E'$ and $\abs{E'}\leq 2n$, we impose local constraints at at most $2^{a+2}n$ distinct tuples $(x,C,\boldsymbol{\mu})$. Hence the total weight of the equations is at most $\frac{2^{a+2}nW^h(4a)^{ha}}{1-\lambda}.$

\paragraph{Choice of $b$.}
For the total weight of the unknowns to exceed that of the equations, it suffices to have $\frac{\eta nbW^h}{2^{h+2}a} >\frac{2^{a+2}nW^h(4a)^{ha}}{1-\lambda},$ or equivalently, $ b(1-\lambda)> \frac{2^{a+h+4}a(4a)^{ha}}{\eta}.$ Since $h=\binom{a}{r}\leq 2^a$, it suffices to require $b(1-\lambda)>\beta$, where $\beta=\frac{2^{a+2^a+4}a(4a)^{a2^a}}{\eta}.$ We show that this condition holds whenever $b\geq\ceil{\beta e^{2\beta}}$. Suppose that $b(1-\lambda)\leq\beta$. Then $\lambda\geq 1-\beta/b$. Since $\beta/b\leq e^{-2\beta}<1/2$, using $1-x\geq e^{-2x}$ for $0\leq x\leq 1/2$, we obtain $ 1-\lambda=2\lambda^b \geq 2\left(1-\frac{\beta}{b}\right)^b \geq 2e^{-2\beta} >\frac{\beta}{b},$ a contradiction.

Thus the total weight of the unknowns is strictly greater than that of the equations, and the linear system has a nonzero solution $Q\in\mathcal{Q}$. By the preceding subsection, $Q$ satisfies \eqref{eq:shifted-vector-relation} for every polynomial vector $\mathbf{q}(t)$ of the prescribed form and every $u\in S$. Moreover, by the definition of $\mathcal{Q}$ and $b\geq h$, we have $\deg_X Q\leq b^2n$ and $\deg_{\bY_0,\ldots,\bY_b}Q\leq h(b-1)\leq b^2.$

\subsection{Removing the dependence on shifts}

The interpolation step based on \cite{BCP26} is now complete. We further extend the obtained polynomial relation to the entire kernel and use the shifts in $S$ to construct the desired polynomial $P_0$, whose degree bounds are independent of $n$.

\paragraph{Extending the relation to the kernel.}
We first show that for every $\mathbf{q}(t)\in\ker(\bv(t)^\top)$ and every $u\in S$,
\begin{equation}\label{eq:shifted-kernel-relation}
    Q(\sigma_u(t),\mathbf{q}(t),\partial^1\mathbf{q}(t),
    \ldots,\partial^b\mathbf{q}(t))=0.
\end{equation}

By Lemma~\ref{lem:kernel-basis}, we can write $\mathbf{q}(t)=\sum_{j=2}^{h}c_j(t)\mathbf{u}_j(t)$ where $c_j(t)\in\F_p(t).$ For each $j\in\{2,\ldots,h\}$, we construct a polynomial $c_j^*(X)\in\F_p(t)[X]$ of degree at most $b$ that agrees with the first $b+1$ coefficients of the expansion of $c_j(t)$ at $t$. More precisely, define
\[
    c_j^*(X)=
    \begin{cases}
        \displaystyle\sum_{\ell=0}^{b}
        (\partial^\ell c_j)(t)(X-t)^\ell,
        & \text{in the additive case},\\[0.8em]
        \displaystyle\sum_{\ell=0}^{b}
        (\partial^\ell c_j)(t)
        \left(\frac{X-t}{t}\right)^\ell,
        & \text{in the multiplicative case}.
    \end{cases}
\]
By the definition of $\tau_z(t)$, we have $ c_j^*(\tau_z(t)) =\sum_{\ell=0}^{b}(\partial^\ell c_j)(t)z^\ell \equiv c_j(\tau_z(t))\pmod{z^{b+1}}.$ Let $\mathbf{q}^*(X)=\sum_{j=2}^{h}c_j^*(X)\mathbf{u}_j(X)$. Then $\mathbf{q}^*(\tau_z(t)) \equiv\mathbf{q}(\tau_z(t))\pmod{z^{b+1}}.$

Recall that \eqref{eq:shifted-vector-relation} holds even when the coefficients of $c_j^*(X)$ lie in an extension field of $\F_p$. Since $\deg_X c_j^*\leq b$, applying \eqref{eq:shifted-vector-relation} to $\mathbf{q}^*(X)$ gives
\[
    Q(X,\mathbf{q}_u^*(X),\partial_X^1\mathbf{q}_u^*(X),
    \ldots,\partial_X^b\mathbf{q}_u^*(X))=0,
\]
where $\mathbf{q}_u^*(X)=\mathbf{q}^*(\sigma_u^{-1}(X))$ and $\partial_X^j$ is defined with respect to $X$, treating $t$ as a constant.

In both the additive and multiplicative cases, we have $\sigma_u^{-1}(\tau_z(\sigma_u(t)))=\tau_z(t)$. Consequently, for every $0\leq j\leq b$,
\[
        (\partial_X^j\mathbf{q}_u^*)(\sigma_u(t))
        =[z^j]\mathbf{q}^*(\sigma_u^{-1}(\tau_z(\sigma_u(t))))=[z^j]\mathbf{q}^*(\tau_z(t))=[z^j]\mathbf{q}(\tau_z(t))
        =\partial^j\mathbf{q}(t).
\]
Setting $X=\sigma_u(t)$ in the above polynomial identity gives \eqref{eq:shifted-kernel-relation}.

\paragraph{Linear independence under shifts.}
We next establish an elementary lemma on the linear independence of polynomials under shifts, which will also be used in Appendix~\ref{sec:root-distribution}.

\begin{lemma}\label{lem:shift-independence}
Let $e_1(t),\ldots,e_m(t)\in\F_p[t]$ be nonzero polynomials whose degrees are pairwise distinct modulo $\abs{G}$. Suppose that $m\leq\abs{S}$. Then there exist distinct elements $u_1,\ldots,u_m\in S$ such that both matrices $\bigl(e_j(\sigma_{u_i}(t))\bigr)_{i,j\in[m]}$ and $\bigl(e_j(\sigma_{u_i}^{-1}(t))\bigr)_{i,j\in[m]}$ are invertible over $\F_p(t)$.
\end{lemma}

\begin{proof}
Write $d_j=\deg e_j$ for $j\in[m]$. We may assume that all $e_j(t)$ are monic.

In the multiplicative case, take $u_i=\gamma^{i-1}$ for $i\in[m]$. The coefficient of $t^{\sum_{j=1}^{m}d_j}$ in the determinant of the first matrix is
\[
    \det\bigl((\gamma^{d_j})^{i-1}\bigr)_{i,j\in[m]}
    =\prod_{1\leq j<\ell\leq m}
    (\gamma^{d_\ell}-\gamma^{d_j}).
\]
This is nonzero since $\gamma$ has order $p-1=\abs{G}$ and the degrees $d_1,\ldots,d_m$ are pairwise distinct modulo $p-1$. The same argument with $\gamma^{-d_j}$ in place of $\gamma^{d_j}$ proves that the second matrix is invertible.

In the additive case, choose any $m$ distinct elements $u_1,\ldots,u_m\in S$. By the Hasse expansion, we have $e_j(t+u_i)=\sum_{k=0}^{d_j}u_i^k\partial^k e_j(t).$ Since $\deg\partial^k e_j\leq d_j-k$, Theorem~\ref{thm:cauchy-binet} shows that the coefficient of $t^{\sum_{j=1}^{m}d_j-\binom{m}{2}}$ in $\det(e_j(t+u_i))_{i,j\in[m]}$ is
\[
    \det(u_i^k)_{\substack{i\in[m]\\0\leq k<m}}
    \det\left(\binom{d_j}{k}\right)_{\substack{0\leq k<m\\j\in[m]}}.
\]
Indeed, the derivative orders $0,\ldots,m-1$ have the smallest possible sum among all choices of $m$ distinct nonnegative derivative orders. Every other choice in the Cauchy-Binet expansion gives a term of strictly smaller degree.

The first determinant is a nonzero Vandermonde determinant since $u_1,\ldots,u_m$ are distinct. Since $m\leq p$ and $d_1,\ldots,d_m$ are pairwise distinct modulo $p=\abs{G}$, the second determinant is nonzero by the determinant identity for binomial coefficients in Section~\ref{subsec:polynomial-matrices}. Hence the first matrix is invertible. Replacing $u_i$ by $-u_i$ proves that the second matrix is also invertible.
\end{proof}

\paragraph{Constructing $P_0$.}
Recall from Section~\ref{subsec:shifts-derivatives} that $U(t)$ is monic of degree $\abs{G}\geq n$ and satisfies $U(\sigma_u(t))=U(t)$ for every $u\in S$. We use this identity to remove the dependence of $Q$ on $t$ other than through $U(t)$.

The polynomials $X^dU(X)^k$ where $0\leq d<\abs{G},\, k\geq 0$, are monic and their degrees $d+k\abs{G}$ run over all nonnegative integers. Thus they form a basis of $\F_p[X]$ over $\F_p$. Since $\deg_X Q\leq b^2n$ and $\abs{G}\geq n$, expanding each coefficient polynomial of $Q$ in this basis gives
\[
    Q(X,\bY_0,\ldots,\bY_b)
    =\sum_{d=0}^{\abs{G}-1}\sum_{k=0}^{b^2}
    X^dU(X)^k Q_{d,k}(\bY_0,\ldots,\bY_b),
\]
where each $Q_{d,k}$ has total degree at most $b^2$.

Collect terms by the power of $U(X)$ and the monomial in the variables $\bY_0,\ldots,\bY_b$. The resulting coefficient polynomials in $X$ have degree less than $\abs{G}$. By Gaussian elimination, we can choose a basis of their $\F_p$-span consisting of polynomials $e_1(X),\ldots,e_m(X)$ with pairwise distinct degrees. Expressing each coefficient polynomial in this basis gives
\begin{equation}\label{eq:Q-decomposition}
    Q(X,\bY_0,\ldots,\bY_b)
    =\sum_{j=1}^{m}e_j(X)
    P_j(U(X),\bY_0,\ldots,\bY_b),
\end{equation}
where $P_j\in\F_p[X,\bY_0,\ldots,\bY_b]$ satisfies $\deg_X P_j\leq b^2$ and $\deg_{\bY_0,\ldots,\bY_b}P_j\leq b^2.$ Since $Q$ is nonzero, at least one of $P_1,\ldots,P_m$ is nonzero.

The number of coefficient polynomials is at most the number of possible powers of $U(X)$ times the number of monomials of total degree at most $b^2$ in the $h(b+1)$ entries of $\bY_0,\ldots,\bY_b$. Hence $m\leq(b^2+1)\binom{h(b+1)+b^2}{b^2}.$ Since $b$ and $h$ are independent of $n$ and $\abs{S}\geq\ceil{\log_2 n}$, we have $m\leq\abs{S}$ for sufficiently large $n$. Moreover, the degrees of $e_1(X),\ldots,e_m(X)$ are distinct and less than $\abs{G}$. Thus Lemma~\ref{lem:shift-independence} gives elements $u_1,\ldots,u_m\in S$ such that the matrix $(e_j(\sigma_{u_i}(t)))_{i,j\in[m]}$ is invertible over $\F_p(t)$.

Fix any $\mathbf{q}(t)\in\ker(\bv(t)^\top)$. By substituting $X=\sigma_{u_i}(t)$ into \eqref{eq:Q-decomposition} and using \eqref{eq:shifted-kernel-relation} together with $U(\sigma_{u_i}(t))=U(t)$, we obtain
\[
    \sum_{j=1}^{m}e_j(\sigma_{u_i}(t))
    P_j(U(t),\mathbf{q}(t),\partial^1\mathbf{q}(t),
    \ldots,\partial^b\mathbf{q}(t))=0
\]
for every $i\in[m]$. Equivalently,
\[
    \begin{pmatrix}
        e_1(\sigma_{u_1}(t)) & \cdots & e_m(\sigma_{u_1}(t))\\
        \vdots & \ddots & \vdots\\
        e_1(\sigma_{u_m}(t)) & \cdots & e_m(\sigma_{u_m}(t))
    \end{pmatrix}
    \begin{pmatrix}
        P_1(U(t),\mathbf{q}(t),\ldots,\partial^b\mathbf{q}(t))\\
        \vdots\\
        P_m(U(t),\mathbf{q}(t),\ldots,\partial^b\mathbf{q}(t))
    \end{pmatrix}
    =\mathbf{0}.
\]
Since the first matrix is invertible, we have
\[
    P_j(U(t),\mathbf{q}(t),\partial^1\mathbf{q}(t),
    \ldots,\partial^b\mathbf{q}(t))=0
    \qquad\text{for every }j\in[m].
\]

Taking $P_0$ to be any nonzero polynomial among $P_1,\ldots,P_m$, we obtain $\deg_X P_0\leq b^2$ and $\deg_{\bY_0,\ldots,\bY_b}P_0\leq b^2$. Moreover, every $\mathbf{q}(t)\in\ker(\bv(t)^\top)$ satisfies
\[
    P_0(U(t),\mathbf{q}(t),\partial^1\mathbf{q}(t),\ldots,\partial^b\mathbf{q}(t))=0.
\]
This completes the proof of Theorem~\ref{thm:vector-interpolation}.

\section{Proofs of the Root Distribution Lemmas}\label{sec:root-distribution}
In this appendix, we prove Lemmas~\ref{lem:higher-derivatives} and~\ref{lem:dimension-growth}. We first establish a degree bound for higher derivatives of $f$ and then prove the lower bound on the growth of the dimensions of $H_m$.

\subsection{Degree bounds for higher derivatives}

We follow the proof of \cite[Lemma~6.6]{HKS26}, given in Appendix~C of their paper. We extend their argument to rational functions and both the additive and multiplicative cases. For our purpose, it is more convenient to bound the degrees of polynomial representations of higher derivatives by including the inverse of an appropriate rational function as an additional function.

\begin{proof}[Proof of Lemma~\ref{lem:higher-derivatives}]
Recall that there exists a nonzero polynomial of total degree at most $2b^2$ that vanishes at $(U,f,\mathcal{D}f,\ldots,\mathcal{D}^bf)$. Choose such a nonzero polynomial $P$ of minimum total degree, and let $u$ be the largest index such that $P$ depends on $Y_u$. Such an index exists since $U$ is nonconstant.

Let $\mathbf{F}(t)=(U,f,\mathcal{D}f,\ldots,\mathcal{D}^uf)$ and write $\Lambda(t):=P_{Y_u}(\mathbf{F}(t)).$ Since $\deg P\leq 2b^2<p$ and $P$ depends on $Y_u$, the polynomial $P_{Y_u}$ is nonzero. By the minimality of $\deg P$, we must have $\Lambda(t)\neq 0$.

Note that for every $j\geq 0$, we have $\mathcal{D}(\mathcal{D}^jf)=\mathcal{D}^{j+1}f$. Recall from Section~\ref{subsec:shifts-derivatives} that $\mathcal{D}U=-1$ in the additive case and $\mathcal{D}U=-1-U$ in the multiplicative case.
Since $P(\mathbf{F}(t))=0$, we have $\mathcal{D}(P(\mathbf{F}(t)))=0$ as well. By the chain rule,
\[
        0=\mathcal{D}(P(\mathbf{F}(t)))
        =(\mathcal{D}U)P_X(\mathbf{F}(t))
        +\sum_{j=0}^{u-1}P_{Y_j}(\mathbf{F}(t))
        \mathcal{D}^{j+1}f
        +\Lambda\mathcal{D}^{u+1}f.
\]
Consequently,
\[
    \mathcal{D}^{u+1}f
    =-\Lambda^{-1}
    \left((\mathcal{D}U)P_X(\mathbf{F}(t))
    +\sum_{j=0}^{u-1}P_{Y_j}(\mathbf{F}(t))
    \mathcal{D}^{j+1}f\right).
\]
Since $\deg P\leq 2b^2$ and $\mathcal{D}U$ is a polynomial of degree at most one in $U$, this gives a polynomial representation of $\mathcal{D}^{u+1}f$ of total degree at most $2b^2+1$ in the functions $U,f,\mathcal{D}f,\ldots,\mathcal{D}^uf,\Lambda^{-1}.$

Given the expression for $\mathcal{D}^{u+1}f$ above, we can obtain expressions for higher derivatives by repeatedly applying $\mathcal{D}$. To bound the degrees of these expressions, we first consider the derivative of each of the above $u+3$ functions.

By the preceding calculation, the derivative of each entry of $\mathbf{F}(t)$ admits a polynomial representation of total degree at most $2b^2+1$ in these functions. Since $\Lambda=P_{Y_u}(\mathbf{F}(t))$ and $\deg P_{Y_u}\leq 2b^2-1$, the product rule gives a polynomial representation of $\mathcal{D}\Lambda$ of total degree at most $(2b^2-2)+(2b^2+1)=4b^2-1.$ Using the identity $\mathcal{D}(\Lambda^{-1})=-\Lambda^{-2}\mathcal{D}\Lambda,$ we obtain a polynomial representation of $\mathcal{D}(\Lambda^{-1})$ of total degree at most $4b^2+1$.

Thus the derivative of each of the functions $U,f,\mathcal{D}f,\ldots,\mathcal{D}^uf,\Lambda^{-1}$ can be expressed as a polynomial of total degree at most $4b^2+1$ in these functions. It follows from the product rule that differentiating any polynomial of total degree at most $d\geq 1$ in these functions gives a polynomial representation of total degree at most $(d-1)+(4b^2+1)=d+4b^2.$ Since $f$ itself has a polynomial representation of degree one, repeated applications of $\mathcal{D}$ show that $\mathcal{D}^if$ has a polynomial representation of total degree at most $1+4b^2i\leq 2(2b^2+1)(i+1)$ in the above functions for every $i\geq 0$, as desired.
\end{proof}

\subsection{Lower bound on dimension growth}

We now prove Lemma~\ref{lem:dimension-growth}. We first bound the rank of evaluations of truncated expansions using the shifts in $S$, and then apply this bound to the function spaces $H_m$.

We use the Smith normal form theorem (Lemma~\ref{lem:smith-normal-form}) and the space $\mathcal{P}_s$ defined in Section~\ref{subsec:shifts-derivatives}.

\begin{lemma}\label{lem:shift-rank}
Let $e_1(t),\ldots,e_\ell(t)\in\F_p[t]$ be nonzero polynomials of degree at most $D_0$ whose degrees are pairwise distinct modulo $\abs{G}$, and suppose that $\ell\leq\abs{S}$. Fix an integer $s\geq 1$. For any $J\subseteq G$, define
\[
    \rho(J):=\dim_{\F_p}\mathrm{span}_{\F_p}
    \left\{
    \left(z^k e_j(\tau_z(y))\bmod z^s\right)_{y\in J}:
    j\in[\ell],\ 0\leq k<s
    \right\}.
\]
If $T\subseteq G$ satisfies $\sigma_u(J)\subseteq T$ for every $u\in S$, then $ s\ell\abs{J}\leq\abs{T}\rho(J)+\ell D_0.$
\end{lemma}

\begin{proof}
By Lemma~\ref{lem:shift-independence}, there exist distinct elements $u_1,\ldots,u_\ell\in S$ such that the polynomial matrix $M(t)=\bigl(e_j(\sigma_{u_i}^{-1}(t))\bigr)_{i,j\in[\ell]}$ has nonzero determinant. Since each entry of $M(t)$ has degree at most $D_0$, we have $\deg\det M(t)\leq\ell D_0$.

For each $x\in G$, consider the linear map
\[
    \mathcal{P}_s^\ell\longrightarrow\mathcal{P}_s^\ell,
    \qquad
    \mathbf{a}(z)\longmapsto
    M(\tau_z(x))\mathbf{a}(z)\bmod z^s.
\]
We first show that the rank loss of this map is at most $\ord_x\det M(t)$. By Lemma~\ref{lem:smith-normal-form}, there exist invertible polynomial matrices $P(t),Q(t)$ such that
\[
    P(t)M(t)Q(t)=\mathrm{diag}(d_1(t),\ldots,d_\ell(t)).
\]
The matrices $P(t)$ and $Q(t)$ remain invertible after substituting $t=\tau_z(x)$ and reducing modulo $z^s$. Thus the rank loss is the sum of the rank losses of multiplication by the diagonal entries $d_j(\tau_z(x))$ modulo $z^s$.

Since $\tau_z(x)-x=z$ in the additive case and $\tau_z(x)-x=xz$ in the multiplicative case, where $x\neq 0$, the polynomial $d_j(\tau_z(x))$ is $z^{\ord_x d_j(t)}$ times a polynomial with nonzero constant term. As noted in Section~\ref{subsec:shifts-derivatives}, multiplication by a polynomial with nonzero constant term is invertible modulo $z^s$. Hence multiplication by $d_j(\tau_z(x))$ on $\mathcal{P}_s$, followed by reduction modulo $z^s$, has rank loss $\min\{s,\ord_x d_j(t)\}$. Consequently, the rank loss of the above linear map is at most
\[
    \sum_{j=1}^\ell\min\{s,\ord_x d_j(t)\}\leq\sum_{j=1}^\ell\ord_x d_j(t) =\ord_x\det M(t),
\]
where the last equality follows by taking determinants in the Smith normal form of $M(t)$.

For each $x\in T$, let $a_x:=\abs{\{i\in[\ell]:\sigma_{u_i}^{-1}(x)\in J\}}.$ Since $\sigma_{u_i}^{-1}(\tau_z(x))=\tau_z(\sigma_{u_i}^{-1}(x))$, keeping only the output coordinates indexed by those $i$ for which $\sigma_{u_i}^{-1}(x)\in J$ gives a linear map of rank at most $\rho(J)$, by the definition of $\rho(J)$.

On the other hand, the original map has rank at least $s\ell-\ord_x\det M(t)$. Deleting $\ell-a_x$ output coordinates reduces its rank by at most $s(\ell-a_x)$, since each coordinate lies in the $s$-dimensional space $\mathcal{P}_s$. Therefore,
\[
    \rho(J)\geq s\ell-\ord_x\det M(t)-s(\ell-a_x)
    =sa_x-\ord_x\det M(t).
\]

Since $\sigma_{u_i}(J)\subseteq T$ for every $i\in[\ell]$, we have $ \sum_{x\in T}a_x=\sum_{i=1}^\ell\abs{\sigma_{u_i}(J)} =\ell\abs{J}.$ Summing the rank bound over all $x\in T$, we obtain
\[
    s\ell\abs{J}\leq\abs{T}\rho(J)+\sum_{x\in T}\ord_x\det M(t)\leq\abs{T}\rho(J)+\deg\det M(t)\leq\abs{T}\rho(J)+\ell D_0,
\]
as desired.
\end{proof}

\begin{proof}[Proof of Lemma~\ref{lem:dimension-growth}]
Fix $m\in\{0,\ldots,v-1\}$ and write $s=v^2$. Recall that $h_m\leq\abs{S}$ for sufficiently large $n$. By Gaussian elimination on the coefficients of the numerators, we can choose a basis $q_1(t),\ldots,q_{h_m}(t)$ of $H_m$ such that $q_i(t)=\frac{e_i(t)}{g_2(t)^m}$ for $i\in[h_m],$ where $e_1(t),\ldots,e_{h_m}(t)$ have pairwise distinct degrees.

To apply Lemma~\ref{lem:shift-rank}, we partition the basis elements according to their numerator degrees. For each $\nu\in\{0,\ldots,\lfloor md/\abs{G}\rfloor\}$, define
\[
    I_\nu:= \left\{i\in[h_m]:  md-(\nu+1)\abs{G}<\deg e_i\leq md-\nu\abs{G} \right\}.
\]
Since the numerator degrees within each group $I_\nu$ are distinct and lie in an interval of length $\abs{G}$, they are pairwise distinct modulo $\abs{G}$. Moreover, $\deg e_i+\nu\abs{G}\leq md$ for every $i\in I_\nu$.

Let $W$ be the $\F_p$-vector space spanned by
\[
    z^\ell U(t)^\nu q_i(\tau_z(t))\bmod z^s,
    \qquad z^\ell U(t)^\nu g(t)q_i(\tau_z(t))\bmod z^s,
\]
for all $\nu$, $i\in I_\nu$, and $0\leq\ell<s$. Every element of $W$ is a polynomial in $z$ of degree less than $s$ whose coefficients are rational functions in $t$ with no poles in $G$.

\paragraph{Lower bound on $\dim_{\F_p}W$.}
Fix a nonempty group $I_\nu$ and let $\rho(J)$ be as in Lemma~\ref{lem:shift-rank} for the polynomials $\{e_i(t):i\in I_\nu\}$. For every $x\in G$, we have $q_i(\tau_z(x))=\frac{e_i(\tau_z(x))}{g_2(\tau_z(x))^m}.$ Since $g_2(\tau_z(x))$ has nonzero constant term $g_2(x)$, multiplication by $g_2(\tau_z(x))^m$ modulo $z^s$ is invertible on $\mathcal{P}_s$. Thus the evaluation vectors
\[
    \left(z^\ell q_i(\tau_z(x))\bmod z^s\right)_{x\in J},
    \qquad i\in I_\nu,\quad 0\leq\ell<s,
\]
span a space of dimension $\rho(J)$ for every $J\subseteq G$.

In particular, we can choose $\rho(E\cap Z)$ elements from the family
\[
    z^\ell q_i(\tau_z(t))\bmod z^s,
    \qquad i\in I_\nu,\quad 0\leq\ell<s,
\]
whose evaluation vectors on $E\cap Z$ are linearly independent. Since $g(x)\neq 0$ for every $x\in G\setminus Z$, multiplying each evaluation coordinate by $g(x)$ preserves linear independence. Hence we can also choose $\rho(G\setminus Z)$ elements from the family
\[
    z^\ell g(t)q_i(\tau_z(t))\bmod z^s,
    \qquad i\in I_\nu,\quad 0\leq\ell<s,
\]
whose evaluation vectors on $G\setminus Z$ are linearly independent.

Together, the evaluation vectors of these two collections on $G$ are linearly independent. Indeed, in any linear relation among them, evaluating on $E\cap Z$ makes all elements from the second collection vanish, since $g$ vanishes on $Z$. The linear independence of the first collection on $E\cap Z$ forces all its coefficients to be zero. Evaluating the remaining relation on $G\setminus Z$ then forces all the other coefficients to be zero.

Since $\abs{I_\nu}\leq h_m\leq\abs{S}$, we can apply Lemma~\ref{lem:shift-rank} with $D_0=md$ and $(J,T)=(E\cap Z,E')$ and $(G\setminus Z,G)$, respectively. Using $\abs{E'},\abs{G}\geq n$, we obtain
\[
\begin{aligned}
    \rho(E\cap Z)+\rho(G\setminus Z)
    &\geq s\abs{I_\nu}
    \left(
    \frac{\abs{E\cap Z}}{\abs{E'}}
    +\frac{\abs{G\setminus Z}}{\abs{G}}
    \right)
    -\abs{I_\nu}md
    \left(\frac{1}{\abs{E'}}+\frac{1}{\abs{G}}\right)\\
    &\geq s\abs{I_\nu}
    \left(1+\delta-\frac{2md}{sn}\right).
\end{aligned}
\]

For each group $I_\nu$, multiply the chosen elements by $U(t)^\nu$ so that they belong to $W$. We claim that the resulting elements from all groups are linearly independent over $\F_p$.

Suppose there is a nontrivial linear relation among these elements. Let $\nu_0$ be the smallest group index with a nonzero coefficient in this relation. Dividing the relation by $U(t)^{\nu_0}$ and evaluating on $G$, all terms from groups with index $\nu>\nu_0$ vanish, since $U(x)=0$ for every $x\in G$. The remaining relation contradicts the linear independence of the chosen evaluation vectors from group $I_{\nu_0}$ on $G$.

Therefore, summing the number of chosen elements over all groups and using $\sum_\nu\abs{I_\nu}=h_m$, we obtain $\dim_{\F_p}W \geq sh_m\left(1+\delta-\frac{2md}{sn}\right).$

\paragraph{Upper bound on $\dim_{\F_p}W$.}
By the definition of $W$, multiplication by $z$ followed by reduction modulo $z^s$ defines a linear map
\[
    L:W\longrightarrow W,
    \qquad w(t,z)\longmapsto zw(t,z)\bmod z^s.
\]
Every element of $\ker L$ has the form $z^{s-1}q(t)$ for some $q(t)\in\F_p(t)$. We show that $q(t)\in H_{m+1}$.

First, multiplying each generator of $W$ by $g_2(t)g_2(\tau_z(t))^m$ and reducing modulo $z^s$ gives a polynomial of one of the forms
\[
    z^\ell U(t)^\nu g_2(t)e_i(\tau_z(t))\bmod z^s,
    \qquad
    z^\ell U(t)^\nu g_1(t)e_i(\tau_z(t))\bmod z^s.
\]
Since $i\in I_\nu$ and $\deg U=\abs{G}$, both polynomials have degree in $t$ at most $\nu\abs{G}+\deg e_i+d\leq(m+1)d.$ Applying the same multiplication to $z^{s-1}q(t)\in W$ gives
\[
    z^{s-1}q(t)g_2(t)g_2(\tau_z(t))^m
    \equiv z^{s-1}q(t)g_2(t)^{m+1}\pmod{z^s},
\]
since the constant term of $g_2(\tau_z(t))$ in $z$ is $g_2(t)$. Comparing the coefficients of $z^{s-1}$ shows that $q(t)g_2(t)^{m+1}$ is a polynomial of degree at most $(m+1)d$.

Second, since $q_i\in H_m$, it can be expressed as a polynomial of total degree at most $ms$ in $U,f,\mathcal{D}f,\ldots,\mathcal{D}^{ms}f$. Recall that $\mathcal{D}U=-1$ in the additive case and $\mathcal{D}U=-1-U$ in the multiplicative case. By the product rule, applying $\mathcal{D}$ to such a representation does not increase its total degree and increases the highest derivative order of $f$ by at most one. Since $p>s$ for sufficiently large $n$, it follows from the relation between $\partial^\ell$ and $\mathcal{D}^\ell$ in Section~\ref{subsec:shifts-derivatives} that, for every $0\leq\ell<s$, the function $\partial^\ell q_i$ can be expressed as a polynomial of total degree at most $ms$ in $U,f,\mathcal{D}f,\ldots,\mathcal{D}^{ms+\ell}f.$

By the definition of $W$ and the expansion of $q_i(\tau_z(t))$, the coefficient of $z^{s-1}$ in any element of $W$ is an $\F_p$-linear combination of functions of the form
\[
    U^\nu\partial^\ell q_i, \qquad U^\nu g\partial^\ell q_i, \qquad i\in I_\nu,\quad 0\leq\ell<s.
\]
Recall that $g$ is an $\F_p$-linear combination of $f,\mathcal{D}f,\ldots,\mathcal{D}^{j-1}f$. Thus each of these functions has a polynomial representation of total degree at most $ms+\nu+1$, involving derivatives of order at most $\max\{ms+s-1,j-1\}$. Since $\nu+1\leq\frac{md}{\abs{G}}+1  \leq vjr+1\leq v^2=s,$ both the total degree and the highest derivative order are at most $(m+1)s=(m+1)v^2$. In particular, $q(t)$ satisfies these bounds. This proves that $q(t)\in H_{m+1}$.

Consequently, $\dim_{\F_p}\ker L\leq h_{m+1}$. Since $L^s(W)=\{0\}$, applying the rank-nullity theorem to the restriction of $L$ to each $L^\ell(W)$ yields
\[
    \dim_{\F_p}W =\sum_{\ell=0}^{s-1} \left(\dim_{\F_p}L^\ell(W) -\dim_{\F_p}L^{\ell+1}(W)\right)\leq s\dim_{\F_p}\ker L \leq sh_{m+1}.
\]
Combining the upper and lower bounds on $\dim_{\F_p}W$ and recalling that $s=v^2$, we obtain $h_{m+1}\geq \left(1+\delta-\frac{2md}{v^2n}\right)h_m,$ as desired.
\end{proof}


\end{document}